%% file: main.tex
\documentclass[lettersize,journal]{IEEEtran}

\usepackage[final]{microtype}

\AtBeginDocument{%
  \setlength{\abovedisplayskip}{4pt plus 1pt minus 1pt}
  \setlength{\belowdisplayskip}{4pt plus 1pt minus 1pt}
  \setlength{\abovedisplayshortskip}{2pt plus 1pt minus 1pt}
  \setlength{\belowdisplayshortskip}{3pt plus 1pt minus 1pt}
}

\usepackage{makecell}
\usepackage{needspace}
\usepackage{notation}
\usepackage{subcaption}
\usepackage{bm}
\usepackage{multirow}

\usepackage{amsmath,amsfonts}
\usepackage{algorithmic}
\usepackage{algorithm}
\usepackage{amsthm}
\usepackage{amssymb}
\usepackage{array}
\usepackage{mathtools}
\usepackage{textcomp}
\usepackage{stfloats}
\usepackage{url}
\usepackage{verbatim}
\usepackage{graphicx}
\usepackage{cite}

\usepackage{booktabs}  
\usepackage{hyperref}  

\usepackage{todonotes}
\usepackage{listings}

\usepackage{xspace}
\usepackage{tikz}
\usetikzlibrary{positioning}
\usetikzlibrary{shapes}

\theoremstyle{plain}
\newtheorem{theorem}{Theorem}
\newtheorem{lemma}{Lemma}

\theoremstyle{definition}
\newtheorem{definition}{Definition}
\newtheorem{example}{Example}
\newtheorem{corollary}{Corollary}

\theoremstyle{remark}
\newtheorem{remark}{Remark}

\usepackage{stmaryrd}
\usepackage{multicol}

\usepackage{pdflscape}
\usepackage{longtable}
\usepackage{booktabs}
\usepackage{enumitem}

\usepackage{tcolorbox}

\newcommand{\resubmit}[1]{#1}

\newcommand{\CASE}[1]{\STATE \textbf{case} #1\textbf{:} \begin{ALC@g}}
\newcommand{\ENDCASE}{\end{ALC@g}}

\newcommand{\DEFAULT}{\STATE \textbf{default:} \begin{ALC@g}}
\newcommand{\ENDDEFAULT}{\end{ALC@g}}
\newcommand{\DEFAULTLINE}[1]{\STATE \textbf{default:} }

\title{Spatial Resiliency in Cyber-Physical Systems}

\author{
Zeyu Zhang,
Hongkai Chen,
\IEEEmembership{Member, IEEE},
Nicola Paoletti,
Shan Lin, 
\IEEEmembership{Senior Member, IEEE},
and Scott A. Smolka
\thanks{The work described in this paper was partially supported by a grant from the Research Grants Council of the Hong Kong Special Administrative Region, China (Project No. CUHK 14201425). \emph{(Corresponding author: Scott A. Smolka.)}}
\thanks{Zeyu Zhang and Shan Lin are with the Department of Electrical
and Computer Engineering, Stony Brook University, Stony Brook,
NY 11794 USA (e-mail: zeyu.zhang.2@stonybrook.edu; 
shan.x.lin@stonybrook.edu).}
\thanks{Hongkai Chen is with Department of Information Engineering, the Chinese University of Hong Kong,
Hong Kong SAR, China (e-mail: hkchen@ie.cuhk.edu.hk).}
\thanks{Nicola Paoletti is with the Department of Informatics,
King's College London, London, U.K.
(e-mail: nicola.paoletti@kcl.ac.uk).}
\thanks{Scott A. Smolka is with the Department of Computer Science,
Stony Brook University, Stony Brook, NY 11794 USA
(e-mail: sas@cs.stonybrook.edu).}
}

\input{defs}

\begin{document}

\maketitle

\begin{abstract}
Resiliency is the ability of a system to quickly recover from a violation (recoverability) and avoid future violations for as long as possible (durability). In the spatial setting, recoverability and durability (now known as \emph{persistency}) are measured in units of distance. Like its temporal counterpart, spatial resiliency plays a crucial role in Cyber-Physical Systems (CPS) but currently lacks a universally accepted formal treatment.

We present a formal framework for reasoning about spatial resiliency in CPS. Our framework is based on the spatial fragment of Spatio-Temporal Reach and Escape Logic (STREL), which we refer to as SREL. 
In this framework, spatial resiliency is given a syntactic characterization in the form of a \emph{Spatial Resiliency Specification} (SpaRS), whose atomic formulas are called S-atoms. 
Given an arbitrary SREL formula $\varphi$ and distance bounds $d_1, d_2$, the S-atom of $\varphi$, $S_{d_1, d_2} (\varphi)$, is the SREL formula $\neg\varphi\reach_{[0,d_1]} (\varphi \reach_{[d_2, \infty)}\varphi)$, 
\resubmit{where $\reach$ is the spatial \emph{Reach} operator}, 
specifying that recovery from a violation of $\varphi$ occurs within distance $d_1$ (\emph{recoverability}), and subsequently that $\varphi$ is maintained along a route of length at least $d_2$ (\emph{persistency}). 
S-atoms can be combined using spatial SREL operators, allowing one to express composite resiliency specifications; e.g., multiple S-atoms must hold, or multiple locations must satisfy an S-atom.
We define a quantitative semantics for SpaRS in the form of a \emph{Spatial Resilience Value} (SpaRV) function $\spresv$ and prove its soundness and completeness w.r.t.\ SREL's Boolean semantics.
The $\spresv$-value for $S_{d_1,d_2}(\varphi)$ is a set of non-dominated $(x_r, x_p)$ pairs, quantifying recoverability and persistency, given that some routes may offer better recoverability while some may provide better persistency. 
In addition, we design algorithms to evaluate the SpaRV for SpaRS formulas. 
Finally, three case studies demonstrate the practical utility of our approach.
\end{abstract}


\input{01_Introduction}
\input{02_Preliminaries}

\input{03_Syntax}

\input{03_EvalAlgorithm}
\input{04_Experiments}

\input{05_Relatedwork}

\section*{Acknowledgments}
The authors used ChatGPT solely to obtain suggestions for improving the manuscript's grammar and wording. All suggestions were reviewed and incorporated only where appropriate. The authors take full responsibility for the manuscript’s content.


\bibliographystyle{IEEEtran}
\bibliography{spatialresilience}

\input{06_Biographies}

\end{document}

%% file: defs.tex
\newcommand{\route}{\tau}

\newcommand{\lserv}{\Sigma}

\newcommand{\reach}{\mathcal{R}}
\newcommand{\escape}{\mathcal{E}}

\newcommand{\sr}{S}
\newcommand{\spresv}{\sigma}
\DeclareMathOperator*{\minre}{\mathop{\min}\nolimits_{\mathit{re}}}
\DeclareMathOperator*{\maxre}{\mathop{\max}\nolimits_{\mathit{re}}}
\newcommand{\precre}{\mathrel{\prec_{\mathit{re}}}}
\newcommand{\succre}{\mathrel{\succ_{\mathit{re}}}}
\newcommand{\eqre}{\mathrel{=_{\mathit{re}}}}

\definecolor{lavander}{cmyk}{0,0.48,0,0}
\definecolor{violet}{cmyk}{0.79,0.88,0,0}
\definecolor{burntorange}{cmyk}{0,0.52,1,0}


%% file: 01_Introduction.tex
\section{Introduction}


Resiliency is commonly understood as an ability to recover from or adjust easily to adversity or change~\cite{dictionary_resiliency}. In ~\cite{chen2022resilience}, a framework for temporal resilience in Cyber-Physical Systems (CPS) is presented, which takes into account how quickly a system recovers from a property violation (\emph{recoverability}), and how long post-recovery the system maintains the property in question (\emph{durability}).

Many CPS are also inherently \emph{spatial}: they operate in physical environments where resources, hazards, and operational conditions are distributed across space.  Correspondingly, once a violation of a property $\varphi$ occurs at a location, spatial resilience requires the system to be able to relocate to another location at which
$\varphi$ holds (within a spatial constraint), and subsequently visit consecutive spatial locations at which $\varphi$ holds (also spatially constrained). We refer to these two aspects of spatial resilience as  \emph{recoverability} and \emph{persistency}, respectively. Example~\ref{example 1} illustrates spatial resiliency using a solar power-driven rover.

To reason formally about the correctness of spatio-temporal behavior,
Spatio-Temporal Reach and Escape Logic (STREL)~\cite{2022STREL}
extends Signal Temporal Logic (STL)~\cite{Donz2010STL,Fainekos2009Robustness,Maler2004STL} 
with \emph{Reach} and \emph{Escape} operators.
\resubmit{STREL adopts the same quantitative semantics
as STL for the Boolean and temporal operators~\cite{Donz2010STL,Fainekos2009Robustness}, and extends it by defining
quantitative semantics for the spatial \emph{Reach} and \emph{Escape} operators.}
The \emph{Reach} operator $\varphi_1 \reach_{[d_1, d_2]} \varphi_2$ of STREL~\cite{2022STREL} describes the behavior of reaching a location satisfying $\varphi_2$ through a route $\tau$ such that the length of $\tau$ belongs to the interval $[d_1, d_2]$, and $\varphi_1$ is satisfied at all locations before the reached location.
\resubmit{Note that \emph{Reach} can be viewed as a spatial counterpart of STL's
Until operator~\cite{Zhao2025RPPV}.}
The \emph{Escape} operator $\escape_{[d_1,d_2]} \varphi$  describes the possibility of escaping from a certain region via a route that passes only through locations satisfying $\varphi$, such that the distance between the starting location and the last location belongs to the interval $[d_1, d_2]$. 

STREL has been applied to mobile ad-hoc networks, transportation systems, and sensor networks, providing a powerful framework for specifying spatio-temporal properties.  STREL, however, is not designed to quantify resilience: it captures spatial reachability and 
safety but not how long (distance-wise) it takes a system to recover from a violation (recoverability) or for how long it can sustain a desired condition 
(persistency).  This limitation motivates the need for a new logic that integrates resilience into spatial reasoning.  

\begin{figure}[t]
    \centering        \includegraphics[width=0.75\linewidth]{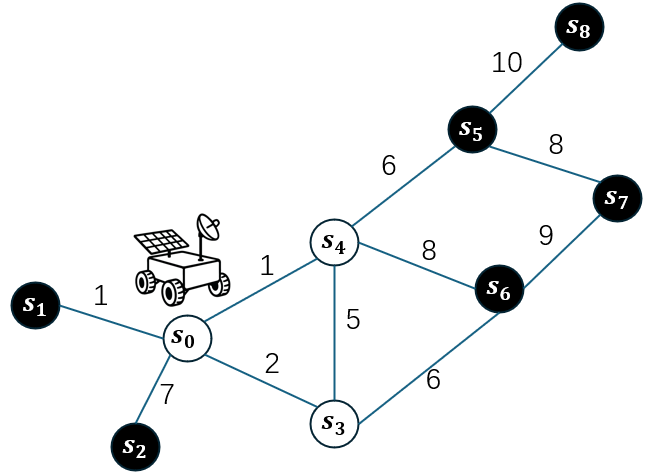}
    \caption{Illustration of a solar power-driven rover and the corresponding spatial distribution of solar power.
    Locations satisfying the property  \texttt{$\varphi= \text{solar\_power}\geq 1\text{kW}$} are shown as black nodes; white nodes indicate locations where the property does not hold.} 
    \label{fig:example}
    \vspace{-0.1in}
\end{figure}
    
\begin{example}[Solar Power-driven Rover]
\label{example 1}
Consider a rover tasked with exploring a new region. It relies on an onboard battery as its energy source, which, when fully charged, allows the rover to travel up to 10~km.
The battery can be recharged using solar power, but the available solar power varies by location.
Assume the rover can only be fully recharged at locations where the solar power is at least 1 kW, as specified by the STREL formula \texttt{$\varphi= \text{solar\_power}\geq1\text{kW}$}. 
Figure~\ref{fig:example} illustrates the region,
where black nodes represent locations satisfying $\varphi$ and white nodes indicate locations where $\varphi$ does not hold. 
Edge weights denote the distances between nodes in kilometers. 
The rover begins at node $s_0$ with a remaining battery to travel up to 9~km. 
Since it cannot recharge at this location, we evaluate its spatial resilience w.r.t.\ $\varphi$ at $s_0$ as follows:

\noindent
\emph{Recoverability}.  The rover must reach a charging node (where $\varphi$ holds) 
\resubmit{without exceeding its remaining battery capacity of $9$ km}
, e.g., by traveling 7~km to $s_5$ or 8~km to $s_6$.
Recoverability quantifies the
distance the rover needs to travel to a recharging node. 
For example, from $s_0$, the rover can take the route $s_0\rightarrow s_3\rightarrow s_6$, covering 8~km. 
Thus, recoverability for this route is 8~km. 

\noindent
\emph{Persistency}. Post-recovery, the rover should be able to continue
exploring along a route comprising only charging nodes.
Persistency thus quantifies how far the rover can travel post-recovery by
visiting locations satisfying $\varphi$.
Persistency post-recovery at $s_6$ is 27 km, since it can travel along $s_6 \rightarrow s_7 \rightarrow s_5 \rightarrow s_8$ and the length of this route is 27~km.
\end{example}

\emph{Our Contributions.} In this paper, we introduce a formal framework for reasoning about spatial resiliency in CPS. 
Our approach builds on the spatial fragment of STREL, excluding temporal operators, which we refer to as SREL.
Within this framework, spatial resiliency is captured using \emph{Spatial Resiliency Specifications} (SpaRSs), whose atomic elements we call S-atoms.
Given an SREL formula $\varphi$ and distance parameters $d_1, d_2$, \,S-atom $S_{d_1, d_2} (\varphi)$ represents the SREL formula $\neg\varphi\reach_{[0,d_1]} (\varphi \reach_{[d_2, \infty)}\varphi)$.
This specification requires that the system can reach a location where $\varphi$ holds within a distance of $d_1$ (recoverability), and the same formula $\varphi$ continues to hold for at least a further distance of $d_2$ (persistency).

S-atoms can be composed using SREL operators to express more complex spatial resiliency requirements such as conjunction ($S_{d_1, d_2}(\varphi_1) \wedge S_{d_3,d_4}(\varphi_2)$), or the requirement that every location within the interval $[d_3,d_4]$ satisfies an S-atom ($\boxbox_{[d_3,d_4]} S_{d_1,d_2}(\varphi)$).
To capture the quantitative aspects of resilience, we introduce the \emph{Spatial Resilience Value} (SpaRV) function $\spresv$ that provides a set of $(x_r,\ x_p)$ pairs for each S-atom.
Here, $x_r$ measures how much shorter the actual recovery route is compared to bound $d_1$, while $x_p$ measures how much longer the persistency route is compared to $d_2$.
We prove that our semantics for SpaRS is both sound and complete with respect to the underlying SREL semantics.

Importantly, our framework does not impose any preference or aggregation between recoverability and persistency.
As a result, the semantics of a SpaRS formula may yield multiple non-dominated $(x_r, x_p)$ pairs, reflecting different tradeoffs between these two aspects. In such cases, we retain all non-dominated pairs to provide a thorough, assumption-free characterization of spatial resilience, using Pareto-inspired optimization to derive the semantics from subformulas.
For instance, in Example~\ref{example 1}, starting from $s_0$, there are distinct, non-dominated recovery-persistency routes: one recovers via $s_0 \rightarrow s_4 \rightarrow s_5$ (length 7) and persists through $s_5 \rightarrow s_7 \rightarrow s_6$ (length 17); another recovers via $s_0 \rightarrow s_3 \rightarrow s_6$ (length 8) and persists along $s_6 \rightarrow s_7 \rightarrow s_5 \rightarrow s_8$ (length 27). 
The former achieves better recoverability (shorter recovery), while the latter yields better persistency (longer sustained satisfaction).

We also present a procedure for computing the SpaRV of a SpaRS formula. 
For S-atoms, we calculate recoverability using Dijkstra's algorithm~\cite{dijkstra1959note} and determine persistency via depth-first search. 
For the Reach and Escape operators, we adopt a flooding-based algorithm~\cite{2022STREL}.
We conduct comprehensive experiments on three case studies: bike sharing system, lane keeping and a solar power-driven rover. 
In these scenarios, we formalize key operational requirements in SREL and evaluate their SpaRVs under various SpaRS specifications. 
Our findings highlight the expressive power and versatility of our spatial resilience framework.



%% file: 02_Preliminaries.tex
\section{Preliminaries}

In this section, we introduce the $A$-spatial model and a spatial fragment of STREL~\cite{2022STREL}. 
\resubmit{
We use $\mathbb{R}$ to denote the set of real numbers, $\mathbb{R}_{>0}$ to denote the set of positive real numbers, and $\mathbb{N}$ to denote the set of non-negative integers.
}

\subsection{A-spatial Model}
\label{SEC: A-spatial Model}
We adopt the definition of $A$-spatial model from Nenzi et al.~\cite{2022STREL}. An $A$-spatial model is a graph with edges having weights from a set $A$.
We consider undirected weighted graphs.
\begin{definition}[$A$-spatial Model~\cite{2022STREL}] 
    An \emph{$A$-spatial model} $\lserv$ is a pair $(L, D)$ where:
    \begin{itemize}
        \item $L$ is a finite set of \emph{locations}; 
        \item $D\subseteq L\times A\times L$ is a \emph{proximity function} associating at most one label $d \in A$ with each distinct pair $l_1$, $l_2\in L$. 
    \end{itemize} 
\end{definition}

Since the graph is undirected, each edge is stored only once in $D$. Thus,
for adjacent locations $l_1,l_2\in L$ with edge weight $d$, $D$
contains exactly one of $(l_1,d,l_2)$ and $(l_2,d,l_1)$.
We will equivalently write  $(l_1,d,l_2)\in D$ as $D(l_1,l_2)=d$ or $l_1 \xleftrightarrow{d} l_2$, meaning that $l_1$ is a \emph{neighbor} of $l_2$ with distance $d \in A$. \resubmit{In this paper, we use $A=\mathbb{R}_{>0}$.}

\begin{definition}[Route~\cite{Balakrishnan2025AFA}]
\label{def: route}
Let $\lserv=(L,D)$ be an $A$-spatial model.  
A \emph{route} $\tau$ through $\lserv$ is a sequence $l_0 l_1\ldots l_k$, $k\in \mathbb{N}$, such that $l_i \in L$, $(l_i,d_i,l_{i+1})\in D$ or $(l_{i+1},d_i,l_i)\in D$, and no edge occurs more than once (but repeated locations are allowed). 
The edge numbers of $\tau$ is denoted $|\tau|$.
A \emph{simple route} is one where no location repeats.
\end{definition}

Let $\route=l_0 l_1\cdots l_k$ be a route. 
We adopt the following notations.
\begin{itemize}
\item $\route[i]$ denotes the $i$-th node in $\route$, namely $l_i$.
\item $\route[..i]$ denotes the prefix of $\route$ up to and including the i-th node, i.e., $l_0 l_1\cdots l_i$.
\item $\tau[i..]$ denotes the suffix of $\route$ starting from the $i$-th node, i.e., $l_i l_{i+1} \cdots l_k$.



\end{itemize}


As in~\cite{Balakrishnan2025AFA}, we assume that the set of locations $L$ is finite and that there are no repeated edges in a route. Thus, the number of routes in a spatial model is finite, and the number of edges in a route $\route$ (denoted by $|\route|$) is also finite. We use $Routes(\lserv)$ to denote the set of routes in $\lserv$, while $Routes(\lserv,l)$ denotes the set of routes starting from $l \in L$.

\begin{definition}[Route Length~\cite{Balakrishnan2025AFA}]
\label{def:distance}
  Let \(\lserv = (L, D)\) be an \(A\)-spatial model, and $\tau$ a route.
  The \emph{route length} of $\tau$, is 

  \begin{displaymath}
    d(\tau) =
    \begin{cases}
      \sum_{i=1}^{|{\tau}|} D(\tau[i-1], \tau[i]) & ~\text{if}~ |\tau| \geq 1 \\
      0                                             & ~\text{otherwise}.
    \end{cases}
  \end{displaymath}

\end{definition}

We use the notation \(d_\tau[i]\) to refer to \(d(\tau[..i])\), i.e., the
length of the prefix of a route \(\tau\) up to the \(i\)th location on
the route, and we use $d_{\tau}[i..]$ to refer to $d_{\tau}(\tau[i..])$. We use~0 for the index $i$ of the first node in a route. 
We define the distance between two locations $l_1,l_2\in L$ in $\lserv$ to be the length of the shortest route connecting the two locations:
\begin{displaymath}
  d_{\lserv}[l_1,l_2] = \min\Set{d_\tau[i] \;\given\; \tau \in Routes(\lserv,l_1),
    \tau[i] = l_2, 
    i\in\mathbb{N}
    }.
\end{displaymath}

\resubmit{
\begin{remark}
We use undirected graphs because many CPS, such as sensor networks and power grids, are naturally modeled with symmetric edges. Our SpaRS framework also extends to directed graphs by defining routes as sequences of directed edges without repeated directed edges. If edges $(s_1,w_1,s_2)$ and $(s_2,w_2,s_1)$ exist, 
they cannot appear together in a route. The syntax, semantics, and algorithms then carry over using directed routes, since Dijkstra's algorithm, DFS, and the flooding algorithm all apply to directed graphs.   
\end{remark}

}

\subsection{Spatial Reach and Escape Logic (SREL)}
\label{SEC:SREL}

STREL~\cite{2022STREL} is a logic for specifying the spatial and temporal behavior of a spatio-temporal signal over an $A$-spatial model. 
In this paper, we only consider the spatial fragment of STREL, which we call SREL.  
\resubmit{Before introducing the syntax of SREL, we first define the spatial signal used by its atomic predicates.}  

\begin{definition}[Spatial Signal] 
\label{def: spatial signal}
Let $\lserv= (L, D)$ be an $A$-spatial model. A \emph{spatial signal} is a function $\xi: L\rightarrow \mathbb{R}^n$.  
\end{definition}


\resubmit{For instance, in Example~\ref{example 1}, the spatial signal \texttt{solar\_power} represents the value of the solar power at each location. 
With the $A$-spatial model and the spatial signal in place,
we can define the \emph{Spatial Reach and Escape Logic} (SREL), which is essentially the spatial fragment of STREL.
}

\begin{definition}[SREL Syntax~\cite{2022STREL}]
The syntax of SREL is
    \begin{equation*}
    \varphi := 
    \mu \mid \neg \varphi \mid \varphi_1 \land \varphi_2 
    \mid \varphi_1 \reach_{[d_1, d_2]} \varphi_2
    \mid \escape_{[d_1, d_2]} \varphi
  \end{equation*}
\end{definition}

\noindent 
Here, $\mu$ denotes an atomic predicate of the form $g(\xi(l))\ge 0$, where $g:\mathbb{R}^n \to \mathbb{R}$ is a real-valued function and $\xi(l)$ is the value of the spatial signal at location $l$.
Moreover, $\neg$ and $\land$ denote the standard Boolean connectives.
\emph{Reach} $\reach$ and \emph{Escape} $\escape$ are spatial operators, where $d_1, d_2 \in \mathbb{R}_{\ge 0}$ represent distance bounds.
The \emph{Reach} operator \(\varphi_1 \reach_{[d_1,d_2]} \varphi_2\) specifies reaching a location $l^{\prime}$ satisfying $\varphi_2$ through a route $\tau$ such that $d_1 \leq d(\tau) \leq d_2$ and $\varphi_1$ is satisfied at all locations \resubmit{before $l^\prime$} along $\tau$.

The \emph{Escape} operator \(\escape_{[d_1, d_2]} \varphi\) specifies escaping from a certain region via a route that passes only through locations that satisfy \(\varphi\) and the distance between the starting location $l$ and the final location $l'$ satisfies $d_1\leq d_{\lserv}[l,l']\leq d_2$.
Note that for \emph{Escape}, the distance constraint is not necessarily over the satisfying route, but the shortest route between the start and end locations. For \emph{Reach}, the distance constraint is with respect to the length of the satisfying route. 

Our case studies make use of two additional spatial operators, the Somewhere $\diamonddiamond$ and Everywhere $\boxbox$ operators, as follows.
\begin{equation*}
    \diamonddiamond_{[d_1, d_2]} \varphi = \top \Reach_{[d_1, d_2]} \varphi , \quad
    \boxbox_{[d_1, d_2]} \varphi = \neg \diamonddiamond_{[d_1, d_2]} \neg
        \varphi
\end{equation*}
The Somewhere operator $\diamonddiamond_{[d_1, d_2]} \varphi$ specifies, from a certain origin, a reachable destination that satisfies $\varphi$ through a route whose length belongs to the interval $[d_1,d_2]$. 
The Everywhere operator $\boxbox_{[d_1, d_2]} \varphi$ specifies that all routes, starting from a certain location, of length within $[d_1, d_2]$, lead to locations where $\varphi$ holds.

SREL's semantics is inspired by STL's quantitative semantics~\cite{Fainekos2009Robustness, Donz2010STL}.

\begin{definition}[SREL Qualitative and Quantitative  Semantics~\cite{2022STREL}]
\label{def: srel semantics}
Let $\lserv=(L, D)$ be an $A$-spatial model, $\xi$ a spatial signal over $L$, $l\in L$, and $\varphi$ an SREL formula.  
The satisfaction relation $(\lserv, \xi, l) \models \varphi$, indicating that signal $\xi$ satisfies $\varphi$ at location $l$, is defined as follows:

\vspace{0.2cm}
\noindent
{\footnotesize
\thinmuskip=1mu
\medmuskip=2mu
\thickmuskip=3mu

\hspace*{-0.6cm}
\begin{minipage}[b]{1.\linewidth}
\vspace{0.2cm}
\begin{tabular}[b]{l@{\hspace{0pt}}c@{\hspace{2.5pt}}l}


$(\lserv, \xi, l)\models \mu$ & $\!\Leftrightarrow$\! & $g(\xi(l))\ge 0$ \\[.2cm]

$(\lserv, \xi,  l)\models \neg \varphi$ & $\!\Leftrightarrow\!$ & $\neg((\lserv, \xi, l) \models \varphi)$ \\[.2cm]

$(\lserv, \xi, l) \models \varphi_1 \wedge \varphi_2$ & $\!\Leftrightarrow\!$ & $(\lserv, \xi, l)\models \varphi_1 \wedge (\lserv, \xi, l)\models \varphi_2 $  \\[.2cm]  

$(\lserv, \xi, l)\models \varphi_1 \reach_{[d_1,d_2]} \varphi_2$ & $\!\Leftrightarrow\!$ & $\exists \tau\in Routes(\lserv, l), i\in\mathbb{N}  \; \text{s.t.}\; d_\tau[i]\in[d_1, d_2]$ \\
&&$ \wedge (\lserv, \xi, \tau[i]) \models \varphi_2 \wedge \forall j<i, (\lserv, \xi, \tau[j])\models \varphi_1$ \\[.2cm] 
 
$(\lserv, \xi, l)\models \escape_{[d_1,d_2]} \varphi$ & $\!\Leftrightarrow\!$ & $\exists \tau\in Routes(\lserv, l), i\in\mathbb{N} \;\text{s.t.}\; d_\lserv[l, \tau[i]]\in [d_1, d_2]$ \\

&&$\wedge \forall j\leq i, (\lserv, \xi, \tau[j]) \models \varphi$\\

\end{tabular}

\end{minipage}
}
\vspace{0.2cm}

The quantitative semantics $\mathbf{n}(\lserv, \xi, \varphi, l)$ of SREL formula $\varphi$ for spatial signal $\xi$ at location $l$ is recursively defined as follows. 

\noindent
{\footnotesize
\begin{minipage}[b]{0.97\linewidth}
\thinmuskip=0mu
\medmuskip=0mu
\thickmuskip=0mu
\vspace{0.1cm}
\hspace*{-0.2cm}
\begin{tabular}[b]{rcl}


$\mathbf{n}( \lserv, \xi, \mu, l)$ & $=$ & $g(\xi(l))$ \\[.2cm]

$\mathbf{n}(\lserv, \xi, \neg\varphi, l)$ & $=$ & $ -\mathbf{n}(\lserv, \xi, \varphi, l)$  \\[.2cm]

$\mathbf{n}( \lserv, \xi, \varphi_1 \wedge \varphi_2, l)$ & $=$ & $ \min(\mathbf{n}( \lserv, \xi, \varphi_1, l) , \mathbf{n}(\lserv, \xi, \varphi_2, l) )$  \\[.2cm]  

 $\mathbf{n}(\lserv, \xi, \varphi_{1} \: $ $\reach_{[d_{1},d_{2}]} \: \varphi_{2}, l)$ & $=$ \\ 
 
\multicolumn{3}{r}{
$\max\limits_{\tau\in Routes(\lserv,l)}
        \max\limits_{i : \bigl(d_{\tau}[i] \in [d_{1},d_{2}]\bigr)}
        \bigl(
            \min (\mathbf{n}(  \lserv, \xi, \varphi_2,  \tau[i]),
            
            \min\limits_{j < i} 
            (    \mathbf{n}(  \lserv, \xi, \varphi_1,  \tau[j]) )  )      %
        \bigr)$} \\[.2cm]

$\mathbf{n}( \lserv, \xi,$ $\escape_{[d_{1},d_{2}]} \: \varphi, l)$ & $=$ & \\
\multicolumn{3}{r}{
$\max\limits_{\tau\in Routes(\lserv,l)}
        ~~\max\limits_{i: \left(d_{\lserv}[l,\tau[i]] \in [d_{1},d_{2}]\right)}
            ~~\min\limits_{j \leq i} 
                (\mathbf{n}(  \lserv, \xi, \varphi,  \tau[j]))$} \\
\end{tabular}
\end{minipage}
}

\end{definition}

%% file: 03_Syntax.tex
\section{Specifying  Spatial Resilience}
In this section, we introduce our Spatial Resilience Specification (SpaRS) language and its quantitative semantics, given in terms of non-dominated recoverability-persistency pairs. 


\subsection{Spatial~Resilience~Specification~(SpaRS) Language }
We introduce SpaRS to reason about the resilience of SREL formulas. Given an SREL formula $\varphi$, spatial resiliency should capture both recoverability and persistency. For this purpose, we use the SREL formula
$\sr_{d_1, d_2} (\varphi) \equiv \neg \varphi \reach_{[0, d_1]} (\varphi \reach_{[d_2, \infty)} \varphi)$ 
to formalize this notion and we will call it an S-atom. 
An S-atom describes the following requirement: if $\varphi$ is violated at the current location, it can be recovered at another location within distance $d_1$; also, it can be subsequently maintained along a route of length at least $d_2$.\footnote{
If the current location already satisfies $\varphi$, then only the persistency requirement remains: $\varphi$ can be maintained along a route of length at least $d_2$.} 
In what follows, we provide the syntax of our SpaRS language, which enables multiple S-atoms to be combined using Boolean and spatial operators.

\begin{definition}[Spatial Resiliency Specification (SpaRS)]
\begin{equation*}
\psi := 
 \top \mid \sr_{d_1,d_2}(\varphi) \mid 
 \neg \psi \mid \psi \land \psi 
\mid \psi \reach_{[d_1,d_2]} \psi
\mid \escape_{[d_1,d_2]} \psi 
\end{equation*}

\noindent
where $\top$ is the truth symbol, $\varphi$ is an SREL formula,
$d_1,d_2\in\mathbb{R}_{\geq 0}$, and
$\sr_{d_1,d_2}(\varphi)\equiv
\neg\varphi\reach_{[0,d_1]}
(\varphi\reach_{[d_2,\infty)}\varphi)$.
  
\end{definition}

SpaRS supports S-atoms and all SREL operators, including the Boolean operators $\neg$, $\land$, and $\lor$, as well as the spatial operators Reach $\reach$ and Escape $\escape$. $\lor$ can be derived from $\land$: $\psi_1\lor\psi_2=\neg(\neg\psi_1\land\neg\psi_2)$. SpaRS also supports the Somewhere $\diamonddiamond$ and Everywhere $\boxbox$ operators, both of which can be expressed in terms of Reach: $\diamonddiamond_{[0, d]} \psi = \top \Reach_{[0, d]} \psi $, $   \boxbox_{[0, d]} \psi = \neg \diamonddiamond_{[0, d]} \neg  \psi$. 

Given an $A$-spatial model $\lserv=(L, D)$, we use $(\lserv,\xi,l)\models \psi$ to indicate that the spatial signal $\xi$ satisfies $\psi$ at location $l\in L$. Boolean satisfiability of a SpaRS formula $\psi$ reduces to the satisfiability of the corresponding SREL formula obtained by replacing $\sr_{d_1,d_2}(\varphi)$ with $\sr_{d_1, d_2} (\varphi) \equiv \neg \varphi \reach_{[0, d_1]} (\varphi \reach_{[d_2, \infty)} \varphi)$.

\vspace{0.5ex}
\begin{remark}
    Why do we define $\sr_{d_1, d_2} (\varphi) = \neg \varphi \reach_{[0,d_1]}(\varphi \reach_{[d_2,\infty)} \varphi)$ instead of $\sr_{d_1, d_2} (\varphi) = \neg \varphi \reach_{[0, d_1]} \escape_{[d_2, \infty)} \varphi$ as the atomic proposition of SpaRS?
    The main reason is that the operators $\reach$ and $\escape$ use different distance metrics in their subscripts. 
    The $\reach$ operator uses the ``route length'' while the $\escape$ operator uses the ``distance between two locations'' as described in Definition~\ref{def:distance}. For example, consider Figure~\ref{fig:example} and two formulas $\neg \varphi \reach_{[0,9]} (\varphi \reach_{[25,\infty)} \varphi)$ and $ \neg \varphi \reach_{[0, 9]} \escape_{[25, \infty)} \varphi$ evaluated at location $s_0$. The former expression is satisfied because it can recover to $s_6$ through route $s_0\rightarrow s_3 \rightarrow s_6$ of length $8<9$, then persist along route $s_6\rightarrow s_7\rightarrow s_5\rightarrow s_8$ of length $27>25$. The latter expression is violated since we cannot find a route post-recovery such that the distance $d_{\lserv}[l_1,l_2]$ between the first location $l_1$ and the last location $l_2$ of this route is at least 25. The most promising route is $s_6\rightarrow s_7\rightarrow s_5\rightarrow s_8$; however, $d_{\lserv}[s_6,s_8] = 8+6+10=24<25$.

\end{remark}

\vspace{0.5ex}
\begin{remark}
We note that any SREL formula $\varphi$ can be expressed as a SpaRS formula $\sr_{0,0} (\varphi)$, and conversely, any SpaRS formula can be converted to an SREL formula by substituting $\sr_{d_1, d_2} (\varphi)$ with $\neg \varphi \reach_{[0, d_1]} (\varphi \reach_{[d_2, \infty)} \varphi)$. 
\emph{Then why do we introduce a new logic, instead of defining an alternative semantics on SREL?} 
\resubmit{First, SpaRS and SREL have different atoms. An SREL atom is a predicate $\mu=g(\xi(l))\ge 0$, while a SpaRS atom is of the form  $\sr_{d_1,d_2}(\varphi)$, where $\varphi$ is an SREL formula and $d_1, d_2$ are recoverability and persistency bounds, respectively. As we will see, the semantics of $\sr_{d_1,d_2}(\varphi)$ is defined with respect to the Boolean satisfaction of $\varphi$ along spatial routes, and yields a set of recoverability-persistency pairs $(x_r,x_p)$. Composite SpaRS formulas then combine such sets of pairs using Boolean and spatial operators.
}
Unlike SREL's quantitative semantics, our quantitative semantics of a SpaRS formula will have three distinguishing features. First, it is \emph{distance-aware} in that our semantics measures the length of recoverability and persistency routes with respect to spatial distance bounds. Second, it is \emph{two-dimensional} in that resiliency is characterized by two coupled quantities, recoverability and persistency, rather than a single value as in SREL. Third, it is \emph{order-aware} in that we introduce a resilience-dominance relation for comparing such two-dimensional valuations; consequently, the semantics of a SpaRS formula is represented as a non-dominated set of pairs.
Furthermore, the SpaRS logic is explicitly designed to express specifications combining spatial resiliency requirements (S-atoms) with Boolean and spatial operators. For example, $\boxbox_{[0, d_3]}\sr_{d_1, d_2}(\varphi)$ means all locations within distance $d_3$ of the current location 
satisfy $\sr_{d_1,d_2}(\varphi)$.
    
\end{remark}

\subsection{Resiliency Dominance Relations}

We first establish the mathematical foundations for a quantitative semantics of SpaRS specifications, expressed as a \emph{Spatial Resilience Value} (SpaRV).
Intuitively, SpaRV quantifies the extent to which recoverability and persistency are satisfied by producing a non-dominated set of pairs $(x_r, x_p)\in \mathbb{R}^2$.
In the atomic case, $x_r$ quantifies how close recovery occurs compared with distance $d_1$, and $x_p$ quantifies, post-recovery, how far the property is maintained compared with distance $d_2$. 
$x_r\ge 0$ ($x_p\ge 0$) implies satisfaction of recoverability (persistency).
Before we define SpaRV, we need to define methods for comparing two $(x_r, x_p)$ pairs. We begin with the standard Pareto dominance relations and
then refine it into resiliency dominance relations.

\begin{figure}
    \centering
    \includegraphics[width=0.75\linewidth]{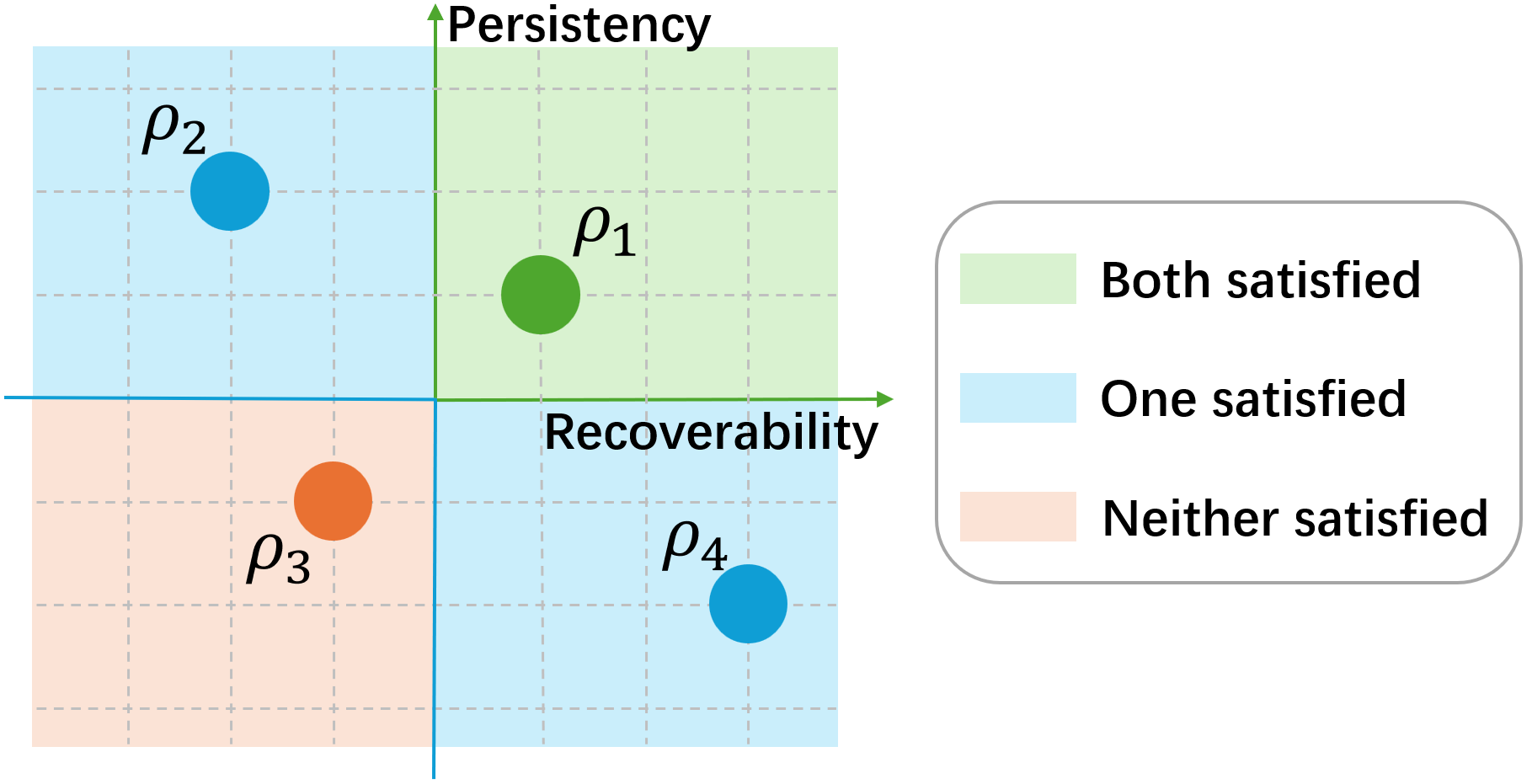}
    \caption{Example resiliency binary relations: $\rho_1$ dominates $\rho_2$ and $\rho_4$, which are mutually non-dominated; $\rho_2$ and $\rho_4$ dominate $\rho_3$.}
    \label{fig:resilience-relation}
\end{figure}

\resubmit{
\begin{definition}[Pareto Dominance Relations~\cite{emmerich2018tutorial}] 
    Let $x,y\in\mathbb{R}^n$,
    and for $i\in\{1,\ldots, n\}$, let $x_i $ and $y_i$ denote the $i$-th coordinate of $x$ and $y$, respectively.
    $x$ Pareto-dominates $y$, denoted $x \succ_P y$, if $\bigl(\forall i\in\{1,\ldots,n\},\, x_i\ge y_i\bigr) \land \bigl(\exists i\in\{1,\ldots,n\},\, x_i>y_i\bigr)$. 
    $x$ is Pareto-dominated by $y$, denoted $x\prec_P y$, if $y\succ_P x$. 
    $x$ and $y$ are mutually non-dominated, if neither $x\succ_P y$ nor $x\prec_P y$.



\end{definition}

}

Following~\cite{chen2022resilience}, we adopt the notion of ``resilience dominance'' captured by the relation $\succre$ in $\mathbb{R}^2$. This relation is needed because the Pareto dominance relation alone does not always rank SpaRV pairs in a way that is consistent with Boolean satisfiability. 
\resubmit{ 
For example, in Figure~\ref{fig:resilience-relation}, consider the four pairs $\rho_1=(1,1)$, $\rho_2=(-2,2)$, $\rho_3=(-1,-1)$, and $\rho_4=(3,-2)$. 
Under Pareto dominance, $\rho_1$ dominates $\rho_3$, but it is mutually non-dominated with $\rho_2$ and $\rho_4$: $\rho_2$ has better persistency but violates recoverability, while $\rho_4$ has better recoverability but violates persistency. 
However, the SpaRV pair $\rho_1$ satisfies both the recoverability and persistency bounds, and should therefore be preferred to $\rho_2$ and $\rho_4$, each of which violates one of the two bounds. We formalize this intuition as follows.

}



\begin{definition}[Resiliency Dominance Relations~\cite{chen2022resilience}]\label{def:binaryrelation}

Let $x,y\in \mathbb{R}^2$ with $x=(x_1,x_2)$, $y=(y_1,y_2)$. The quantity $\sum_{i=1}^{2}[x_i\ge 0]$ counts the number of non-negative elements in $x$, and analogously for $y$.  We say that
$x$ resilience-dominates $y$, denoted $x \succre y$, if one of the following holds:
\begin{enumerate}
    \item $\sum_{i=1}^{2}[x_i\ge 0]>\sum_{i=1}^{2}[y_i\ge 0]$; or
    \item $\sum_{i=1}^{2}[x_i\ge 0]=\sum_{i=1}^{2}[y_i\ge 0]$ and $x\succ_P y$.
\end{enumerate}
We denote by $\precre$ the dual of $\succre$. If neither $x\succre y$ nor $x \precre y$, then $x$ and $y$ are \emph{mutually non-dominated}, denoted $x =_{re} y$.
Under this ordering, a \emph{non-dominated set} $S$ is such that $x=_{re} y$ for all $x,y \in S$. 
\end{definition}

In the rest of the paper, when we say \emph{dominate}, we mean \emph{resilience-dominate}.
\resubmit{Figure~\ref{fig:resilience-relation} illustrates the intuition: pairs satisfying both bounds dominate pairs satisfying exactly one bound, which in turn dominate pairs satisfying neither bound.}
For any $x,y\in \mathbb{R}^2$, either $x\succre y$, $x\precre y$, or $x\eqre y$.
Note that $x\eqre\mathbf{0}$ is equivalent to $x=\mathbf{0}$.

\resubmit{

\begin{lemma}
\label{lemma: 1}
Relations $\succre$ and $\precre$ are strict partial orders.
\end{lemma}

\begin{proof}
We prove the result for $\succre$; the proof for $\precre$ is analogous. For $x=(x_1,x_2)\in\mathbb{R}^2$, let $ c(x)=\sum_{i=1}^{2}\mathbf{1}[x_i\ge 0]$.

(1)~\emph{Irreflexivity}. $x\succre x$ does not hold since $\sum_{i=1}^{2}[x_i\ge 0]=\sum_{i=1}^{2}[x_i\ge 0]$, but $x$ does not Pareto-dominate itself.


(2)~\emph{Transitivity.} Assume $x\succre y$  and $y\succre z$. We show that $x\succre z$. Since $x\succre y$, either $c(x)>c(y)$, or $c(x)=c(y)$ and $x\succ_P y$. Similarly, $y\succre z$ implies either $c(y)>c(z)$, or $c(y)=c(z)$ and $y\succ_P z$. If $c(x)>c(y)$, then from $y\succre z$ we have $c(y)\ge c(z)$. Therefore $c(x)>c(z)$, and hence $x\succre z$ by the first condition of Definition~\ref{def:binaryrelation}. It remains to consider the case where $c(x)=c(y)$ and $x\succ_P y$. If $c(y)>c(z)$, then $c(x)>c(z)$, so again $x\succre z$. Otherwise, $c(y)=c(z)$ and $y\succ_P z$. Since $c(x)=c(y)=c(z)$ and the Pareto-dominance relation is transitive~\cite{Deb2001MultiObjective}, which implies $x\succ_P z$, we have $x\succre z$ by the second condition of Definition~\ref{def:binaryrelation}.

(3)~\emph{Asymmetry}. Since $\succre$ is irreflexive and transitive, it is asymmetric: if both $x\succre y$ and $y\succre x$ held, transitivity would imply
$x\succre x$, contradicting irreflexivity.
\end{proof}

}

\begin{lemma}
\label{lemma:eq-preserve-sign}
For any $x,y\in\mathbb{R}^2$ with $x\eqre y$, the following hold:
\begin{enumerate}
    \item $y\succre \mathbf{0} \Longleftrightarrow x\succre \mathbf{0}$.
    \item $y\precre \mathbf{0}\Longleftrightarrow x\precre \mathbf{0}$.
\end{enumerate}
\end{lemma}


A non-dominated set $S\subseteq\mathbb{R}^2$ is defined as a set whose elements are all mutually non-dominated. 
A special case is that if a non-dominated set contains $\mathbf{0}$, it must contain only $\mathbf{0}$ since, by Definition~\ref{def:binaryrelation}, all pairs different from $\mathbf{0}$ either dominate or are dominated by $\mathbf{0}$. 
\resubmit{
Next, we introduce the concepts of maximum and minimum resilience sets, which can be viewed as Pareto fronts, with dominance defined by the resiliency dominance relations $\succ_{re}$ rather than the  Pareto dominance relations $\succ_P$.
Specifically, $\max_{re}$
retains the optimal non-dominated resiliency pairs, while $\min_{re}$
retains the worst non-dominated resiliency pairs.
}

\begin{definition}[Maximum and Minimum Resilience Sets]
\label{max-min-set}
Let $P\subseteq \mathbb{R}^2$ with $P\neq\emptyset$. The
\emph{maximum resilience set} of $P$, denoted $\maxre(P)$, is:
\[
\maxre(P)=\{x\in P \mid \nexists y\in P \text{ s.t. } y\succre x\}.
\]
The \emph{minimum resilience set} of $P$, denoted $\minre(P)$, is:
\[
\minre(P)=\{x\in P \mid \nexists y\in P \text{ s.t. } x\succre y\}.
\]
\end{definition}



\begin{corollary}
   Maximum and minimum resilience sets are non-empty and non-dominated sets.    
\end{corollary}


\resubmit{
For example, the pairs in Figure~\ref{fig:resilience-relation} form a set $P=\{(1,1), (-2,2), (-1,-1), (3,-2)\}$. We have $\maxre(P)=\{(1,1)\}$ and $\minre(P)=\{(-1,-1)\}$.

}

\begin{lemma}
\label{lemma:minre-positive}
Let $P \subseteq \mathbb{R}^2$ with $P \neq \emptyset$.
\begin{enumerate}
    \item $\exists x \in \minre(P)$ \text{s.t.} $x \succre \mathbf{0}
    \Longleftrightarrow
    \forall y \in P,\; y \succre \mathbf{0}$.
    \item $\exists x \in \maxre(P)$ \text{s.t.} $x \precre \mathbf{0}
    \Longleftrightarrow
    \forall y \in P,\; y \precre \mathbf{0}$.
\end{enumerate}
\end{lemma}

\begin{proof}
We prove~1) in both directions;
2) follows analogously.

($\Rightarrow$) Assume there exists $x \in \minre(P)$ such that $x \succre \mathbf{0}$. By Definition~\ref{max-min-set}, for every $y \in P$, we have
$y \succre x$ or $y \eqre x$.
If $y \succre x$, then by transitivity of $\succre$ and $x \succre \mathbf{0}$, we get $y \succre \mathbf{0}$. If $y \eqre x$, then by Lemma~\ref{lemma:eq-preserve-sign}, we also get $y \succre \mathbf{0}$. Hence, $\forall y \in P,\; y \succre \mathbf{0}$.

($\Leftarrow$) Assume that $\forall y \in P,\; y \succre \mathbf{0}$. Since $P \neq \emptyset$, the set $\minre(P)$ is nonempty. Let $x \in \minre(P)$. Because $\minre(P) \subseteq P$, we have $x \succre \mathbf{0}$. Therefore, $\exists x \in \minre(P) \ \text{s.t.} \ x \succre \mathbf{0}$.
\end{proof}

\subsection{Spatial Resilience Value Semantics} 

Next, we formally introduce the semantics for our SpaRS logic. Its definition makes use of maximum and minimum resilience sets. 
Our semantics of a SpaRS formula produces a non-dominated set, which implies that all pairs in such a set are equivalent from a Boolean satisfiability standpoint. 
This is because $x_r\geq 0$ ($x_p\geq 0$) implies Boolean satisfaction of the recoverability (persistency) portion of an $S_{d_1, d_2} (\varphi)$ expression. This property will be useful in Theorem ~\ref{theorem: soundness and completeness}, where we show that our semantics is sound and complete with respect to the Boolean semantics of SREL. 
For notational convenience, given a family of sets $P_\alpha$ and a condition $C(\alpha)$ on the index $\alpha$, we write $\minre\limits_{\alpha:C(\alpha)} P_\alpha := \minre(\bigcup\limits_{\alpha:C(\alpha)} P_\alpha)$, and similarly for $\maxre$.

\begin{definition}[Spatial Resilience Value (SpaRV)] 
\label{sprs quantitative semantics}
Let $\lserv=(L, D)$ be an $A$-spatial model, $\xi$ a spatial signal over $L$, $l\in L$, and $\psi$ a SpaRS specification.
The SpaRV $\spresv(\lserv, \xi, \psi, l)$ of $\psi$ with respect to $\xi$ at $l$ is given as a set of distance pairs $(x_r, x_p)\in\mathbb{R}^2$. 

For $\psi$ an S-atom of the form $\sr_{d_1,d_2}(\varphi), \varphi$ an SREL formula, 

\noindent
{\footnotesize 
\thinmuskip=0mu
 \medmuskip=0mu
 \thickmuskip=0mu
\begin{equation} 
\begin{aligned} 
\spresv(\lserv,\xi,\sr_{d_1,d_2}(\varphi),l)
=& \maxre\Bigl(
\{(-\infty,-\infty)\} \cup
\maxre_{\tau\in Routes(\lserv,l)}
\bigl\{(x_r,x_p) \mid \exists i\ \text{s.t.} \\
&
\forall j<i,\;(\lserv,\xi,\tau[j])\models\neg\varphi
~\land~
\forall k\ge i,\;(\lserv,\xi,\tau[k])\models\varphi
\bigr\}
\Bigr)
\end{aligned}
\label{equ:sprs-atom-semantics}
\end{equation}
}

where $x_r=d_1-d_{\tau}[i]$ and $x_p=d_{\tau}[i..]-d_2$.


For $\psi=\top$,
{
\footnotesize
\[
\spresv(\lserv, \xi, \top, l) = \{ (\infty, \infty) \}
\]
}

The SpaRV of a composite SpaRS formula is defined inductively as follows,
\vspace{-0.1cm}
    \begin{table}[!h]
    \hspace*{-0.4cm}
{\footnotesize
\begin{minipage}[b]{1.\linewidth}
  
\begin{tabular}[b]{rcl}


$\spresv(\lserv, \xi, \neg\psi, l)$ & $=$ & $ \{(-x,-y): (x,y) \in \spresv(\lserv, \xi, \psi, l) \}$  \\[.1cm]

$\spresv( \lserv, \xi, \psi_1 \wedge \psi_2, l)$ & $=$ & $\minre \bigl(\spresv( \lserv, \xi, \psi_1, l) \cup  \spresv(\lserv, \xi, \psi_2, l)\bigr)$  \\[.1cm]

$\spresv(\lserv, \xi, \psi_{1} \: \reach_{[d_{1},d_{2}]} \: \psi_{2}, l)$ & $=$ \\[.1cm]
 
\multicolumn{3}{r}{
\thinmuskip=0mu
 \medmuskip=0mu
 \thickmuskip=0mu
 
$\maxre\limits_{\tau\in Routes(\lserv,l)}
        \maxre\limits_{i: \bigl(d_{\tau}[i] \in [d_{1},d_{2}]\bigr)}
    \minre\bigl(
            \spresv(\lserv,\xi, \psi_2,\tau[i]) \cup
            \minre\limits_{j<i} \! 
                \spresv(\lserv, \xi,\psi_1,\tau[j])          %
        \bigr)$} \\[.1cm]
        
$\spresv( \lserv, \xi,\escape_{[d_{1},d_{2}]} \: \psi, l)$ & $=$ & \\[.1cm]

\multicolumn{3}{r}{

$\maxre\limits_{\tau\in Routes(\lserv,l)}
        ~~\maxre\limits_{i : \bigl(d_{\lserv}[l,\tau[i]] \in [d_{1},d_{2}]\bigr)}
            ~~\minre\limits_{j \leq i} \
                \spresv(  \lserv, \xi, \psi,  \tau[j]) $ \hspace{.3cm} } \\

\end{tabular}

\end{minipage}
	\label{tab:SpREL quantitative Semantics}
	}
\end{table}

\end{definition}

The SpaRV of disjunction $\lor$, Somewhere $\diamonddiamond$, and Everywhere $\boxbox$ can be derived as follows:
{\footnotesize
    \begin{align*}
    \spresv( \lserv, \xi, \psi_1 \vee \psi_2, l)  &= && \maxre \bigl(\spresv( \lserv, \xi, \psi_1, l) \cup  \spresv(\lserv, \xi, \psi_2, l)\bigr)  \\[.1cm]
    \spresv(\lserv, \xi, \diamonddiamond_{[d_1, d_2]} \psi) &=&& \maxre\limits_{\tau \in Routes(\lserv, l)} \maxre\limits_{i : \bigl(d_{\tau}[i] \in [d_{1},d_{2}]\bigr)} \spresv(\lserv, \xi, \psi, \tau[i])  \\
    \spresv(\lserv, \xi, \boxbox_{[d_1,d_2]} \psi)  &= && \minre\limits_{\tau \in Routes(\lserv, l)} \minre\limits_{i : \bigl(d_{\tau}[i] \in [d_{1},d_{2}]\bigr)} \spresv(\lserv, \xi, \psi, \tau[i])
\end{align*}
}

Consider first Eq.~(\ref{equ:sprs-atom-semantics}). Suppose there are multiple routes starting from $l$ with the property that 
there exists an index $i$ such that all nodes with index $<i$ satisfy $\neg \varphi$ and all nodes with index $\geq i$ satisfy $\varphi$.
In this case, $\tau[i]$ is the first node at which $\varphi$ becomes satisfied over $\tau$ starting from $l$, and afterwards $\varphi$ remains satisfied at all locations of $\tau$, corresponding to recoverability and persistency, respectively. 
Thus, we use $d_{\tau}[i]$, the distance over $\tau[..i]$, to quantify recoverability and $d_{\tau}[i..]$, the distance over $\tau[i..]$, to quantify persistency. 
Value $x_r=d_1-d_{\tau}[i]$ quantifies how close the recoverability node occurs compared with the distance bound $d_1$.

If $x_r\ge0$, the recoverability bound requirement is satisfied because a shorter (closer) recovery implies satisfaction. $x_p=d_{\tau}[i..] -d_2$ quantifies how long $\varphi$ is maintained compared with the distance bound $d_2$. If $x_p\ge0$, the persistency bound requirement is satisfied because longer persistency implies satisfaction. Furthermore, $\spresv(\lserv, \xi, S_{d_1,d_2}(\varphi), l)$ is a maximum resilience set that includes maximum $(x_r, x_p)$ pairs corresponding to different routes. If there does not exist a route $\tau$ starting from $l$ that reaches a location at which $\varphi$ is satisfied, then the semantics returns $\{(-\infty, -\infty)\}$, representing the worst-case recoverability and persistency. Thus, the SpaRV of an S-atom is a non-empty, non-dominated set.

\resubmit{ 
The SpaRV for composite SpaRS formulas follows the structure of the SREL quantitative semantics,
but operates over sets of $(x_r, x_p)$ pairs by using $\maxre$ and $\minre$ in place of $\max$ and $\min$, respectively.
} For $\land$ and $\boxbox$, we consider the minimum resilience set. For $\lor$ and $\diamonddiamond$, we consider the maximum resilience set. For $\reach$ and $\escape$, we consider nested maximum and minimum resilience sets. 
Thus, the SpaRV of SpaRS formulas is a non-empty, non-dominated set.



\vspace{0.5ex}
\resubmit{
\begin{remark}
Our SpaRV semantics  is inspired by the ReSV semantics of~\cite{chen2022resilience}, and we reuse its resilience-dominance relation and maximum (minimum) resilience set. However, SpaRS is not a direct substitution of time by space. In~\cite{chen2022resilience}, a temporal resiliency atom is evaluated along a discrete-time signal and returns a singleton set whose element is a pair determined by the shortest recovery time and the subsequent duration of satisfaction. In SpaRS, an atomic formula $S_{d_1,d_2}(\varphi)$ is evaluated over the spatial signals occurring along spatial routes. This may return a set of multiple non-dominated pairs, as different routes may yield incomparable tradeoffs between recovery and persistency, a situation that does not occur in~\cite{chen2022resilience}. Consequently, formula evaluation in SpaRS (as we will show) requires graph algorithms: shortest recovery routes via Dijkstra’s algorithm, longest persistency routes by DFS, and flooding algorithms for Reach/Escape evaluation.
\end{remark}
}


\begin{example}
    In Example~\ref{example 1}, $\varphi$ specifies whether the solar power at a location is sufficient to fully charge the rover. We evaluate the semantics of the following SpaRS formulas at location $s_0$ of Figure~\ref{fig:example}.  
    \begin{itemize}[leftmargin=*]
        \item $\sr_{9, 12}(\varphi)$.
        The semantics of this S-atom yields two non-dominated pairs. One route $s_0 \rightarrow s_3 \rightarrow s_6 \rightarrow s_7\rightarrow s_5\rightarrow s_8$ induces the pair $(x_r, x_p) = (9-8, 27-12) = (1,15)$. The other route $s_0 \rightarrow s_4 \rightarrow s_5\rightarrow s_7 \rightarrow s_6$ induces the pair $(x_r, x_p) = (9-7, 17-12)= (2,5)$. Since $(1,15)$ and $(2, 5)$ are non-dominated, we have $ \spresv(\lserv, \xi, \sr_{9,12} (\varphi), s_0) = \{(1,15),\allowbreak (2,5)\}$. 
        
        
        \item $\boxbox_{[0,5]} \sr_{9,12} (\varphi)$. Locations $s_0, s_1, s_3, s_4$ are within distance $[0,5]$ of $s_0$.  We thus have $\spresv(\lserv, \xi, \sr_{9, 12} (\varphi), s_0) $ $= $ $\{(2,5), \allowbreak (1,15)\} $, 
        $
        \spresv(\lserv, \xi,$ $ \sr_{9, 12} (\varphi), s_1)$ $ = $ $\{(9,-12)\},$
        $        \spresv(\lserv, \xi,$ $ \sr_{9, 12} (\varphi), s_3)$ $ = $ $\{(3,15)\}$, 
        $        \spresv(\lserv, \xi, \sr_{9, 12} (\varphi), s_4) $ $= $ $\{(3,$$ 5),$ $ (1,15)\} 
        $. The Everywhere operator selects the minimum pairs from them. Thus, $\spresv(\lserv, \xi, \allowbreak \boxbox_{[0,5]} \sr_{9,12} (\varphi), \allowbreak s_0) = \{(9,-12)\}$.     
    \end{itemize}
    
\end{example}

\vspace{0.5ex}
\begin{remark}
We define the S-atom SpaRV over routes without repeated edges for two main reasons.
First, allowing edges to repeat would make the persistency distance arbitrarily large or even unbounded, which is not meaningful for resiliency analysis. 
For example, if two adjacent nodes $l_1$ and $l_2$ both satisfy $\varphi$, then the route $l_1 \rightarrow l_2 \rightarrow l_1 \rightarrow l_2 \rightarrow \cdots$ can be extended indefinitely, yielding infinite persistency. 
Second, recoverability is determined by the shortest distance to a node satisfying $\varphi$.  Thus, any route that repeats edges is  longer than necessary when it comes to recovery and therefore irrelevant for computing recovery distances. 
\end{remark}


\begin{lemma}
\label{lemma:nondom-positive}
Let $\lserv=(L, D)$ be an $A$-spatial model, $\xi$ a spatial signal over $L$, $\psi$ a SpaRS formula, and $l \in L$. Let $\mathcal{V}=\spresv(\lserv,\xi,\psi,l)$. Then
\begin{enumerate}
    \item $\exists x \in \mathcal{V}\ \text{s.t.}\ x \succre \mathbf{0}
    \Leftrightarrow
    \forall y \in \mathcal{V},\ y \succre \mathbf{0}.$

    \item $\exists x \in \mathcal{V}\ \text{s.t.}\ x \precre \mathbf{0}
    \Leftrightarrow
    \forall y \in \mathcal{V},\ y \precre \mathbf{0}.$
\end{enumerate}

\end{lemma}

\begin{proof} 
We prove 1) in both directions; 2) can be proven analogously.

\noindent
($\Leftarrow$)
The implication
$\forall y \in \mathcal{V},\ y \succre \mathbf{0}
\;\Rightarrow\;
\exists x \in \mathcal{V}\ \text{s.t.}\ x \succre \mathbf{0}$
is immediate.

\noindent
($\Rightarrow$)
Assume that there exists
$x \in \mathcal{V}$ such that $x \succre \mathbf{0}$.
Since $\mathcal{V}$ is a non-dominated set, for every
$y \in \mathcal{V}$ we have $y \eqre x$, i.e., neither
$y \succre x$ nor $y \precre x$ holds.
Let $x=(x_1,x_2)$ and $y=(y_1,y_2)$. By
Definition~\ref{def:binaryrelation}, $x \succre \mathbf{0}$ means that
$x_1,x_2 \ge 0$ and $x \neq \mathbf{0}$. Suppose that $y \succre \mathbf{0}$ does not hold.
Then either $y_1<0$, $y_2<0$, or $y=\mathbf{0}$. In each case, we have
$x \succre y$ by Definition~\ref{def:binaryrelation}, which contradicts $y \eqre x$ . Hence $y \succre \mathbf{0}$.
Since $y$ was arbitrary, it follows that
$\forall y \in \mathcal{V},\ y \succre \mathbf{0}$.
Therefore,
$\exists x \in \mathcal{V}\ \text{s.t.}\ x \succre \mathbf{0}
\;\Rightarrow\;
\forall y \in \mathcal{V},\ y \succre \mathbf{0}$.
%
\end{proof}

\begin{theorem}[Soundness and Completeness of SpaRS Semantics]
\label{theorem: soundness and completeness}
Let $\lserv=(L, D)$ be an $A$-spatial model, $\psi$ a SpaRS specification, $\xi$ a spatial signal over $L$, and $l\in L$ a location. Assume the SpaRV $\spresv(\lserv, \xi, \psi, l)\neq\{\mathbf{0}\}$.
Then the following results hold:
\begin{enumerate}
    \item $\exists x \in \spresv(\lserv, \xi, \psi, l) \; s.t. \; x\succre \mathbf{0} 
    \Longleftrightarrow(\lserv, \xi, l) \models \psi $
    \item $\exists x \in \spresv(\lserv, \xi, \psi, l) \; s.t. \; x\precre \mathbf{0} \Longleftrightarrow(\lserv, \xi, l) \models \neg \psi $
\end{enumerate}
    
\end{theorem}

 
\begin{proof}
We prove 1) in both directions by structural induction on $\psi$; ~2) can be proven analogously.

\smallskip
\noindent
$(\Rightarrow)$ \quad $\exists x \in \spresv(\lserv,\xi,\psi,l)$ s.t. $x \succre \mathbf{0} \Rightarrow (\lserv,\xi,l)\models \psi$.

\smallskip
\noindent
\underline{\textbf{Case} $\psi=\sr_{d_1,d_2}(\varphi)$.}
Assume $x=(x_r,x_p)\in \spresv(\lserv,\xi,\sr_{d_1,d_2}(\varphi),l)$ and $x\succre \mathbf{0}$. Then $x_r,x_p\ge 0$. By Definition~\ref{sprs quantitative semantics}, there exists a route $\tau\in Routes(\lserv,l)$ and an index $i\in\mathbb{N}$ such that $d_\tau[i]\in[0,d_1]$, $(\lserv,\xi,\tau[j])\models\neg\varphi$ for all $j<i$, and for the suffix route $\tau'=\tau[i..]$ there exists $i'\in\mathbb{N}$ such that $d_{\tau'}[i']\in[d_2,\infty)$ and $(\lserv,\xi,\tau'[j'])\models\varphi$ for all $j'\le i'$. Hence $(\lserv,\xi,\tau[i])\models \varphi \reach_{[d_2,\infty)} \varphi$, and thus $(\lserv,\xi,l)\models \neg\varphi \reach_{[0,d_1]}(\varphi \reach_{[d_2,\infty)}\varphi)$, i.e., $(\lserv,\xi,l)\models \sr_{d_1,d_2}(\varphi)$.

\smallskip
\noindent
\underline{\textbf{Case} $\psi=\neg\psi_1$.}
Assume $\exists x\in \spresv(\lserv,\xi,\neg\psi_1,l)$ s.t. $x\succre \mathbf{0}$. By Definition~\ref{sprs quantitative semantics}, $\spresv(\lserv,\xi,\neg\psi_1,l)=\{(-x_r,-x_p):(x_r,x_p)\in\spresv(\lserv,\xi,\psi_1,l)\}$. Hence $\exists y\in \spresv(\lserv,\xi,\psi_1,l)$ s.t. $y\precre \mathbf{0}$. By the induction hypothesis, $(\lserv,\xi,l)\not\models \psi_1$. Therefore $(\lserv,\xi,l)\models \neg\psi_1$.

\smallskip
\noindent
\underline{\textbf{Case} $\psi=\psi_1\wedge\psi_2$.}
Assume $\exists x\in \spresv(\lserv,\xi,\psi_1\wedge\psi_2,l)$ s.t. $x\succre \mathbf{0}$. By Definition~\ref{sprs quantitative semantics}, $\spresv(\lserv,\xi,\psi_1\wedge\psi_2,l)=\minre\bigl(\spresv(\lserv,\xi,\psi_1,l)\cup \spresv(\lserv,\xi,\psi_2,l)\bigr)$. By Lemma~\ref{lemma:minre-positive}, every element of $\spresv(\lserv,\xi,\psi_1,l)\cup \spresv(\lserv,\xi,\psi_2,l)$ is $\succre \mathbf{0}$. Hence every element of each of the two sets is $\succre \mathbf{0}$, and by Lemma~\ref{lemma:nondom-positive}, each set contains a positive witness. By the induction hypothesis, $(\lserv,\xi,l)\models \psi_1$ and $(\lserv,\xi,l)\models \psi_2$. Therefore $(\lserv,\xi,l)\models \psi_1\wedge\psi_2$.

\smallskip
\noindent
\underline{\textbf{Case} $\psi=\psi_1 \reach_{[d_1,d_2]} \psi_2$.}
Assume $\exists x\in \spresv(\lserv,\xi,\psi_1 \reach_{[d_1,d_2]} \psi_2,l)$ s.t. $x\succre \mathbf{0}$. By Definition~\ref{sprs quantitative semantics}, there exists a route $\tau\in Routes(\lserv,l)$ and an index $i\in\mathbb{N}$ such that $d_\tau[i]\in[d_1,d_2]$ and $\exists x'\in \minre\Bigl(\spresv(\lserv,\xi,\psi_2,\tau[i])\cup \minre_{j<i}\spresv(\lserv,\xi,\psi_1,\tau[j])\Bigr)$ s.t. $x'\succre \mathbf{0}$. By Lemma~\ref{lemma:minre-positive}, every element of $\spresv(\lserv,\xi,\psi_2,\tau[i])$ is $\succre \mathbf{0}$, and every element of $\minre_{j<i}\spresv(\lserv,\xi,\psi_1,\tau[j])$ is $\succre \mathbf{0}$. Applying Lemma~\ref{lemma:minre-positive} again, every element of $\spresv(\lserv,\xi,\psi_1,\tau[j])$ is $\succre \mathbf{0}$ for all $j<i$. By Lemma~\ref{lemma:nondom-positive} and the induction hypothesis, $(\lserv,\xi,\tau[i])\models \psi_2$ and $(\lserv,\xi,\tau[j])\models \psi_1$ for all $j<i$. Therefore $(\lserv,\xi,l)\models \psi_1 \reach_{[d_1,d_2]} \psi_2$.

\smallskip
\noindent
\underline{\textbf{Case} $\psi=\escape_{[d_1,d_2]}\psi_1$.}
Assume $\exists x\in \spresv(\lserv,\xi,\escape_{[d_1,d_2]}\psi_1,l)$ s.t. $x\succre \mathbf{0}$. By Definition~\ref{sprs quantitative semantics}, there exists a route $\tau\in Routes(\lserv,l)$ and an index $i\in\mathbb{N}$ such that $d_\lserv[l,\tau[i]]\in[d_1,d_2]$ and $\exists x'\in \minre_{j\le i}\spresv(\lserv,\xi,\psi_1,\tau[j])$ s.t. $x'\succre \mathbf{0}$. By Lemma~\ref{lemma:minre-positive}, every element of $\spresv(\lserv,\xi,\psi_1,\tau[j])$ is $\succre \mathbf{0}$ for all $j\le i$. Hence, by Lemma~\ref{lemma:nondom-positive} and the induction hypothesis, $(\lserv,\xi,\tau[j])\models \psi_1$ for all $j\le i$. Therefore $(\lserv,\xi,l)\models \escape_{[d_1,d_2]}\psi_1$.

\vspace{3ex}
\noindent
$(\Leftarrow)$ \quad $(\lserv,\xi,l)\models \psi \Rightarrow \exists x \in \spresv(\lserv,\xi,\psi,l)$ s.t. $x\succre \mathbf{0}$.


\smallskip
\noindent
\underline{\textbf{Case} $\psi=\sr_{d_1,d_2}(\varphi)$.}
Assume $(\lserv,\xi,l)\models \neg\varphi \reach_{[0,d_1]}(\varphi \reach_{[d_2,\infty)}\varphi)$. Then there exists a route $\tau\in Routes(\lserv,l)$ and an index $i\in\mathbb{N}$ such that $d_\tau[i]\in[0,d_1]$, $(\lserv,\xi,\tau[j])\models\neg\varphi$ for all $j<i$, and $(\lserv,\xi,\tau[i])\models \varphi \reach_{[d_2,\infty)}\varphi$. Hence there exists a suffix route $\tau'=\tau[i..]$ and an index $i'\in\mathbb{N}$ such that $d_{\tau'}[i']\in[d_2,\infty)$ and $(\lserv,\xi,\tau'[j'])\models\varphi$ for all $j'\le i'$. Let $x_r=d_1-d_\tau[i]$ and $x_p=d_{\tau'}[i']-d_2$. Then $x=(x_r,x_p)\succre \mathbf{0}$ and, by Definition~\ref{sprs quantitative semantics}, $x\in \spresv(\lserv,\xi,\sr_{d_1,d_2}(\varphi),l)$.

\smallskip
\noindent
\underline{\textbf{Case} $\psi=\neg\psi_1$.}
Assume $(\lserv,\xi,l)\models \neg\psi_1$. Then $(\lserv,\xi,l)\not\models \psi_1$. By the induction hypothesis for statement 2) in the negative form, there exists $x\in \spresv(\lserv,\xi,\psi_1,l)$ such that $x\precre \mathbf{0}$. By Definition~\ref{sprs quantitative semantics}, $-x\in \spresv(\lserv,\xi,\neg\psi_1,l)$ and $-x\succre \mathbf{0}$.

\smallskip
\noindent
\underline{\textbf{Case} $\psi=\psi_1\wedge\psi_2$.}
Assume $(\lserv,\xi,l)\models \psi_1\wedge\psi_2$. Then $(\lserv,\xi,l)\models \psi_1$ and $(\lserv,\xi,l)\models \psi_2$. By the induction hypothesis, there exist $x_1\in \spresv(\lserv,\xi,\psi_1,l)$ and $x_2\in \spresv(\lserv,\xi,\psi_2,l)$ such that $x_1\succre \mathbf{0}$ and $x_2\succre \mathbf{0}$. By Lemma~\ref{lemma:nondom-positive}, every element of each set is $\succre \mathbf{0}$. Therefore every element of $\spresv(\lserv,\xi,\psi_1,l)\cup \spresv(\lserv,\xi,\psi_2,l)$ is $\succre \mathbf{0}$, and hence, by Lemma~\ref{lemma:minre-positive}, there exists $x\in \minre\bigl(\spresv(\lserv,\xi,\psi_1,l)\cup \spresv(\lserv,\xi,\psi_2,l)\bigr)$ such that $x\succre \mathbf{0}$. Thus $\exists x\in \spresv(\lserv,\xi,\psi_1\wedge\psi_2,l)$ s.t. $x\succre \mathbf{0}$.

\smallskip
\noindent
\underline{\textbf{Case} $\psi=\psi_1 \reach_{[d_1,d_2]} \psi_2$.}
Assume $(\lserv,\xi,l)\models \psi_1 \reach_{[d_1,d_2]} \psi_2$. Then there exists a route $\tau\in Routes(\lserv,l)$ and an index $i\in\mathbb{N}$ such that $d_\tau[i]\in[d_1,d_2]$, $(\lserv,\xi,\tau[i])\models \psi_2$, and $(\lserv,\xi,\tau[j])\models \psi_1$ for all $j<i$. By the induction hypothesis, there exists $x_2\in \spresv(\lserv,\xi,\psi_2,\tau[i])$ such that $x_2\succre \mathbf{0}$, and for each $j<i$ there exists $x_j\in \spresv(\lserv,\xi,\psi_1,\tau[j])$ such that $x_j\succre \mathbf{0}$. By Lemma~\ref{lemma:nondom-positive}, every element of $\spresv(\lserv,\xi,\psi_2,\tau[i])$ and every element of $\spresv(\lserv,\xi,\psi_1,\tau[j])$ for $j<i$ is $\succre \mathbf{0}$. Hence, by Lemma~\ref{lemma:minre-positive}, there exists $x'\in \minre\Bigl(\spresv(\lserv,\xi,\psi_2,\tau[i])\cup \minre_{j<i}\spresv(\lserv,\xi,\psi_1,\tau[j])\Bigr)$ such that $x'\succre \mathbf{0}$. Therefore, $\exists x\in \spresv(\lserv,\xi,\psi_1 \reach_{[d_1,d_2]} \psi_2,l)$ s.t. $x\succre \mathbf{0}$.

\smallskip
\noindent
\underline{\textbf{Case} $\psi=\escape_{[d_1,d_2]}\psi_1$.}
Assume $(\lserv,\xi,l)\models \escape_{[d_1,d_2]}\psi_1$. Then there exists a route $\tau\in Routes(\lserv,l)$ and an index $i\in\mathbb{N}$ such that $d_\lserv[l,\tau[i]]\in[d_1,d_2]$ and $(\lserv,\xi,\tau[j])\models\psi_1$ for all $j\le i$. By the induction hypothesis, for every $j\le i$ there exists $x_j\in \spresv(\lserv,\xi,\psi_1,\tau[j])$ such that $x_j\succre \mathbf{0}$. By Lemma~\ref{lemma:nondom-positive}, every element of $\spresv(\lserv,\xi,\psi_1,\tau[j])$ is $\succre \mathbf{0}$ for all $j\le i$. Hence, by Lemma~\ref{lemma:minre-positive}, there exists $x\in \minre_{j\le i}\spresv(\lserv,\xi,\psi_1,\tau[j])$ such that $x\succre \mathbf{0}$. Therefore $\exists x\in \spresv(\lserv,\xi,\escape_{[d_1,d_2]}\psi_1,l)$ s.t. $x\succre \mathbf{0}$.
\end{proof}

%% file: 03_EvalAlgorithm.tex
\section{Evaluation Algorithm}\label{sec:evaluation}

We present a procedure for evaluating SpaRS formulas to obtain the SpaRV. It takes as input an $A$-spatial model $\lserv=(L, D)$, a spatial signal $\xi$, a SpaRS formula $\psi$, and returns the SpaRV, i.e., a set of $(x_r, x_p)$ pairs,  for each location $s\in L$.
The evaluation proceeds inductively over the syntax tree of $\psi$ in a bottom-up fashion, starting with the S-atoms at the leaves; this is similar to the monitoring process in STREL~\cite{2022STREL} and STL~\cite{Donz2013robustmonitoring}.
In particular, we developed Algorithm~\ref{alg:EvalS} for evaluating S-atoms, while adapting the algorithms in~\cite{2022STREL} to evaluate the Reach and Escape operators.

\subsection{Evaluation of $S_{d_1,d_2}(\varphi)$}\label{sec:evaluate-S}

\begin{algorithm}[t]
  \caption{EvalS$((L, D), \, d_1\geq0, \, d_2\geq0, \, \varphi:\text{SREL formula}, \xi: \text{spatial signal})$ }
  \label{alg:EvalS}
  \begin{algorithmic}[1]
    \STATE Compute $L_{\varphi},L_{\neg\varphi}$ of $\xi$ with SREL Monitor~\cite{2022STREL}.
    \STATE Initialize $F[s]=\{(-\infty,-\infty)\}$ for all $s\in L$.
    \FOR{each $v\in L_{\varphi}$}
        \STATE \textbf{// Stage 1: recoverability from all $s$ to $v$}
        \STATE $U = L_{\neg\varphi}\cup\{v\}$ 
        \STATE $D[U] = \{(u,d,nbr)\in D \mid u\in U,\ nbr\in U\}$.
        \STATE Initialize $\mathrm{rec}[u]= \infty$ for all $u\in L_{\neg\varphi}$ ; $\mathrm{rec}[v]= 0$ 
        \STATE Priority queue $Q=\{(0,v)\}$.
        \WHILE{$Q\not=\emptyset$ }
          \STATE Pop $(d^{\prime},u)$ from $Q$ with smallest $d^{\prime}$; \textbf{continue} if $d^{\prime}\neq \mathrm{rec}[u]$.
          \FORALL{$(x,d)$ s.t.
            $(u,d,x)\in D[U]\lor(x,d,u)\in D[U]$}
              \IF{$d^{\prime}+d < \mathrm{rec}[x]$}
                \STATE $\mathrm{rec}[x] = d^{\prime}+d$
                \STATE push $(\mathrm{rec}[x],x)$ into $Q$
              \ENDIF
            \ENDFOR
        \ENDWHILE

      \STATE \textbf{// Stage 2: persistency starting from $v$ in $\Sigma_\varphi$}
      \STATE $d_v = \displaystyle\sum_{(u,d,x)\in D[L_v]} d$
        \IF{$\big(\forall u\in L_v:\ \deg(u)= 0 \pmod 2\big)$ or $\big(|\{u\in L_v\ | \ \deg(u)=1 \pmod 2\}|=2 \ \wedge\ \deg(v)=1\big)$} \STATE $per=d_v$  

        \ELSE
        \STATE $per= 0$ 
        \STATE LIFO stack $S=(v,\ \mathbf{0}^m,\  0)$ 
        \WHILE{$S\not=\emptyset$}
          \STATE Pop $(u,used,acc)$ from $S$; 
          \STATE $per = \max(per,acc)$.
          \FOR{each $(x,\,k,\,d)\in \mathsf{adj}_v(u)$ with $used_k=0$}
            \STATE push $\big(x,\ used \lor \mathbf{e}_k,\ acc + d\big)$ into $S$
          \ENDFOR
        \ENDWHILE
        \ENDIF
    \STATE \textbf{// Combiner}    
    \STATE $F[v] = \{(d_1, per-d_2)\}$
        
    \FORALL{ $s\in L_{\neg\varphi}$ s.t. $\text{rec}[s]<\infty$}
        \STATE $F[s]=\maxre(F[s] \cup \{(d_1-\mathrm{rec}[s],per-d_2)\})$
      \ENDFOR
    \ENDFOR
    \STATE \textbf{return} $F$
  \end{algorithmic}
\end{algorithm}



We design a two-stage Algorithm~\ref{alg:EvalS} for computing the SpaRV of
$S_{d_1,d_2}(\varphi)$. The SpaRV consists of all maximal resilience pairs $(x_r, x_p)$, where each pair corresponds to a recovery route followed by a persistency route. To ensure maximality, the recovery route should be as short as possible, while the persistency route should be as long as possible.

Our procedure first considers a node $v$ satisfying $\varphi$ as a candidate recovery node and computes its associated $(x_r,x_p)$ pair. 
Stage~1 computes the shortest recoverability distance from each starting location to $v$ using Dijkstra’s algorithm. Stage~2 computes the longest persistency distance reachable from $v$ by 
performing a depth-first search over the graph.
By evaluating every  node satisfying $\varphi$ as a candidate recovery node and collecting the resulting $(x_r, x_p)$ pairs, the algorithm derives the  maximal resilience set for each starting node. 

For ease of presentation, we define specific subgraphs associated with a SREL formula $\varphi$. We define $L_{\varphi} \;=\; \{l\in L \mid (\lserv, \xi, l)\models \varphi \}$ and $
  L_{\neg\varphi} \;=\; L\setminus L_{\varphi}$.
For $S\subseteq L$, the induced edge set is
$  D[S] \;=\; \{\, (u,d,v)\in D \mid u\in S \ \land\ v\in S \,\}$.
We now have $\lserv_\varphi=(L_\varphi, D[L_\varphi])$.


\noindent \textbf{Stage 1.} Given a node $v\in L_\varphi$, the goal is to find the length of the shortest route starting from node $s$ and ending at node $v$, along which all nodes violate $\varphi$ except node $v$, for all $s\in L_{\neg\varphi} $.
This is computed by a single Dijkstra run on the subgraph $(L_{\neg\varphi}\cup\{v\},D[L_{\neg\varphi}\cup\{v\}])$ with source $v$.

\noindent \textbf{Stage 2.} Let $L_v$ and $D[L_v]$ be the sets of nodes and edges of the connected component of $\lserv_{\varphi}$ that contains $v$, and let $\deg(u)$ be the degree of a node $u\in L_v$ in the subgraph $\lserv_v=(L_v, D[L_v])$.
The goal is to find the length of the longest route starting from $v$ in $\lserv_v$.
To facilitate this computation, we first introduce the notations used in Algorithm~\ref{alg:EvalS}.
Let $d_v= \sum_{(u,d,x)\in D[L_v]} d$.
Assign a bijection (edge indexing) $\kappa: D[L_v]\to \{0,1,\dots,m-1\}$.
We represent edge usage by a bit-vector $used\in\{0,1\}^m$, where $used_k=1$ if the edge with index $k$ has been visited, thus forbidding future revisits.
$\mathbf{0}^m$ denotes a vector containing $m$ bits of 0.
The length-$m$ vector $\mathbf{e}_k\in \{0,1\}^m$ has a 1 at position $k$ and 0 at all other bits.
Then $used \vee \mathbf{e}_k$ denotes the bitwise OR operation that marks edge $k$ as visited.
For each node $u\in L_v$, let $\mathsf{adj}_v(u)$ be the set of triples $(x,k,d)$, where node $x$ is a neighbor of $u$, 
$k$ and $d$ are the index and distance of the edge between nodes $u$ and $x$, respectively. 

With these notations in place, we compute the longest route from $v$ as follows.
We first check whether $\lserv_v$ admits an Eulerian circuit or an Eulerian trail starting at $v$. If either condition holds, then the longest route starting from $v$ traverses every edge exactly once, and hence has length $d_v$. Otherwise, we perform a depth-first search over $\lserv_v$, respecting the edge-usage mask $used$, to enumerate all routes from $v$, and return the maximum accumulated distance encountered.    




\noindent\textbf{Combiner.} For each candidate recovery node $v\in L_{\varphi}$, Stage~1 returns recoverability for all starting locations $s\in L_{\neg\varphi} \cup \{v\}$; Stage~2 returns the length of the persistency route starting from $v$.
For every starting location $s\in L_{\neg\varphi}$, we return the maximal resilience pairs over all recovery nodes $v\in L_{\varphi}$. For every starting location $s\in L_\varphi$, since recovery occurs on $s$ itself, we return $(x_r,x_p)=(d_1, per-d_2)$.



\textit{Complexity}:
Stage~1 runs Dijkstra's algorithm once per $v\in L_{\varphi}$ on the subgraph with nodes set $L_{\neg\varphi}\cup\{v\}$ and edges set $D[L_{\neg\varphi}\cup\{v\}]$. We denote the number of nodes and edges in this subgraph by $|V|$ and $|E|$ respectively. Thus, the time complexity of one iteration is $O((|E|+|V|)\log|V|)$~\cite{dijkstra1959note}.
Stage~2 searches for the longest route in $\lserv_v$. The time complexity is linear when an Eulerian shortcut applies; 
otherwise, it is exponential in the number of edges $|D[L_v]|$ (exhaustive DFS).

\subsection{Spatial Operators} For the Reach and Escape operators, we adopt the flooding algorithm of~\cite{2022STREL}. In particular, we use the \emph{BoundedReach} and \emph{Escape} algorithms of~\cite{2022STREL} to evaluate the Reach and Escape operators. Since our semantics of a SpaRS formula is defined as a set of non-dominated $(x_r, x_p)$ pairs, we change $\max$ and $\min$ to $\maxre$ and $\minre$, respectively. 

\emph{BoundedReach}. For the formula $\psi_1 \reach_{[d_1,d_2]}\psi_2$, assume that the SpaRV of $\psi_1$ and $\psi_2$ has already been computed at every location~$l$: $s_1(l)=\spresv(\lserv,\xi,\psi_1,l)$ and
$s_2(l)=\spresv(\lserv,\xi,\psi_2,l)$. For each node $l$, the algorithm maintains a
set $s(l)$ of non-dominated resiliency pairs. A queue $Q$
is initialized with all nodes having a starting value of $s_2(l)$.
During the flood, each entry $(l, v, d^{\prime})$ is back-propagated
along edges $(l',d,l)$ or $(l, d, l')$.
The updated distance $d'' = d^{\prime} + d$ is discarded if $d'' > d_2$.
Otherwise, the new semantics $v' = \minre(v \cup s_1(l'))$ is valid.
If $d_1 \le d'' \le d_2$, then $v'$ is a valid witness value for
$l'$, and the maintained result is updated by
$s(l') = \maxre(s(l') \cup v')$.
If $d'' < d_2$, the tuple $(l', v', d'')$ is reinserted into the queue,
continuing the flooding until convergence.
The final result $s$ returns the SpaRV at each location.


\emph{Escape}. For the formula $\escape_{[d_1,d_2]}\psi$, assume that
$s_1(l)=\spresv(\lserv,\xi,\psi,l)$ has already been computed for every location $l$.
The algorithm maintains a matrix $e(l,l')$, initialized by
$e(l,l)=s_1(l)$ and $\{(-\infty,-\infty)\}$ elsewhere. 
For every non-bottom entry $e(l,r)$ and every location $l'$ adjacent
to $l$, the algorithm computes
$v'=\minre\bigl(s_1(l')\cup e(l,r)\bigr)$
and updates
$e(l',r)=\maxre\bigl(e(l',r)\cup v'\bigr)$
whenever the update improves the current value. Propagation continues
until a fixpoint is reached.
Finally,
$s(l)=
\maxre\left(
\bigcup_{l':\, d_\Sigma(l,l')\in[d_1,d_2]}
e(l,l')
\right)$
returns the SpaRV of $\escape_{[d_1,d_2]}\psi$ at each location.

\resubmit{

Following~\cite{2022STREL}, the monitoring algorithms for the spatial operators have polynomial complexity in the graph size.
Let $|L|$ and $|E|$ denote the numbers of nodes and edges, respectively. 
For \emph{BoundedReach} with a finite upper distance bound $d_2$, let $d_{\min}$ be the minimum edge distance, and let $k=\min\{i\in\mathbb{N}\mid i\cdot d_{\min}>d_2\}$. 
Thus, $k$ bounds the number of edge extensions that can be explored before the accumulated route distance must exceed $d_2$. 
Let $\beta_{d_2}$ denote the number of distinct accumulated distance values that may arise within these $k$ extensions. 
Then \emph{BoundedReach} runs in
$O(k\cdot\beta_{d_2}\cdot |L|\cdot |E|)$, while \emph{Escape} runs in
$O(|L|\cdot |E|)$.

For SpaRS, the propagated value at each flooding state is no longer a scalar value but a non-dominated set of pairs.
Thus, the number of flooding states is bounded as in SREL, while each per-step update incurs an additional cost for applying $\maxre$ or $\minre$. 
For $\psi_1\mathcal{R}_{[d_1,d_2]}\psi_2$, let $U=\bigcup_{l\in L}\left(\sigma(\Sigma,\xi,\psi_1,l)\cup\sigma(\Sigma,\xi,\psi_2,l)\right)$.
Since $\maxre$ and $\minre$ only select pairs from their input sets, $|U|$ upper-bounds the size of every non-dominated pair set propagated at a node. Hence, the time complexity is
$O(k\cdot\beta_{d_2}\cdot |L|\cdot |E|\cdot C(|U|))$,
where $C(|U|)$ is the cost of applying $\maxre$ or $\minre$ to a set of
at most $|U|$ pairs. 
Similarly, for $\mathcal{E}_{[d_1,d_2]}\psi$, the time complexity is
$O(|L|\cdot |E|\cdot C(|U|))$, where
$U=\bigcup_{l\in L}\sigma(\Sigma,\xi,\psi,l)$.

$C(|U|)$ can be implemented in $O(|U|\log |U|)$ time. 
For a set $P\subseteq U$ , we first compute $c(x)=\sum_{i=1}^{2}\mathbf{1}[x_i\ge 0]$ for every pair $x\in P$.
To compute $\maxre(P)$, we discard all pairs whose $c(x)$ is smaller than $\max_{y\in P}c(y)$.
Within the remaining pairs,
we need to compute the Pareto fronts, which can be done in $O(|P|\log |P|)$ time~\cite{kung1975maxima,blunck2010inplace}.
Their algorithm sorts the pairs by one coordinate, then scans once while maintaining the best value of the other coordinate.
The computation of $\minre(P)$ is analogous. 

}

%% file: 04_Experiments.tex
\section{Case studies}
To illustrate the utility of our spatial resiliency framework, we present three case studies: bike sharing system, lane keeping, and a solar power-driven rover. 
We implemented our evaluation procedure (see Section~\ref{sec:evaluation}) in Python on a computer with an Intel Core i7-14700K CPU, 32 GB DDR5 memory, and the Windows~11 operating system. We present the Boolean and quantitative semantics for each case study. Our implementation and case studies are publicly available \footnote{https://github.com/supermagicianman/Spatial-resiliency}.

\begin{figure*}[h]
    \centering
    \begin{subfigure}[t]{0.35\linewidth}
        \centering
        \includegraphics[width=\linewidth]{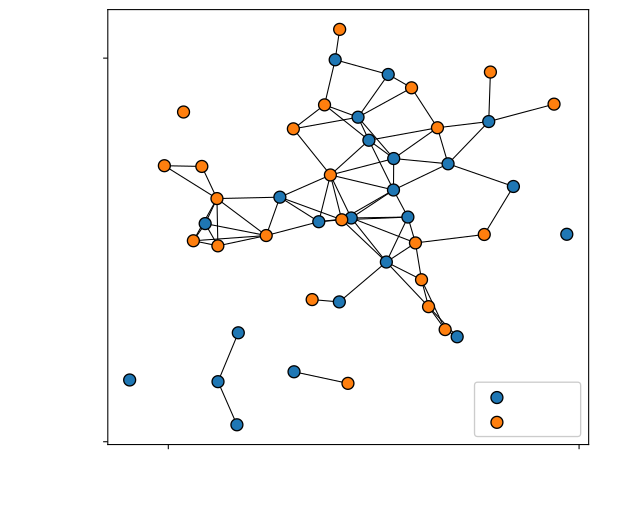}
        \caption{Bike docking stations in the city of Melbourne.}
        \label{fig:bike-map}
    \end{subfigure}
    \hspace{0.1\linewidth}
    \begin{subfigure}[t]{0.35\linewidth}
        \centering
        \includegraphics[width=\linewidth]{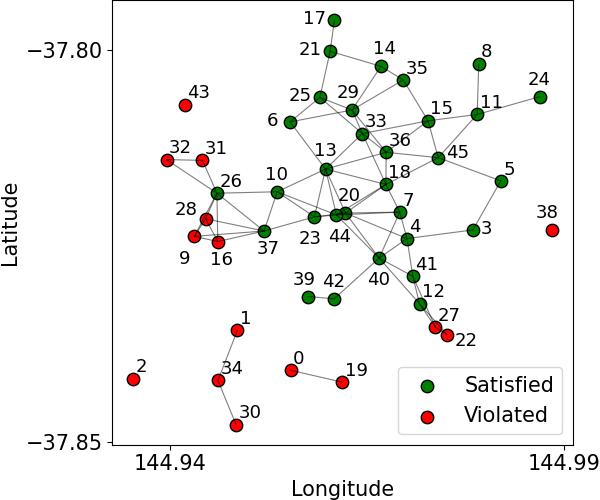}
        \caption{$\psi_1 = \sr_{1000,2000} (\varphi_1)$}
        \label{fig:bike-psi1}
    \end{subfigure}

    \vspace{1em} 

    \begin{subfigure}[t]{0.35\linewidth}
        \centering
        \includegraphics[width=\linewidth]{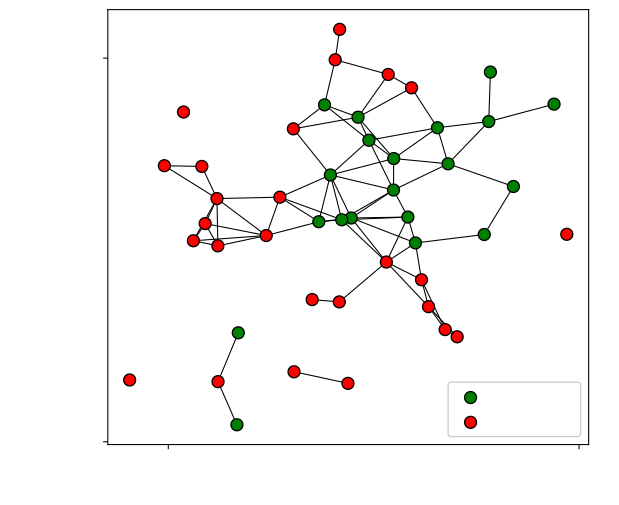}
        \caption{$\psi_2 = \sr_{1000,1000}(\boxbox_{[0,500]} \varphi_1)$}
        \label{fig:bike-psi2}
    \end{subfigure}
    \hspace{0.1\linewidth}
    \begin{subfigure}[t]{0.35\linewidth}
        \centering
        \includegraphics[width=\linewidth]{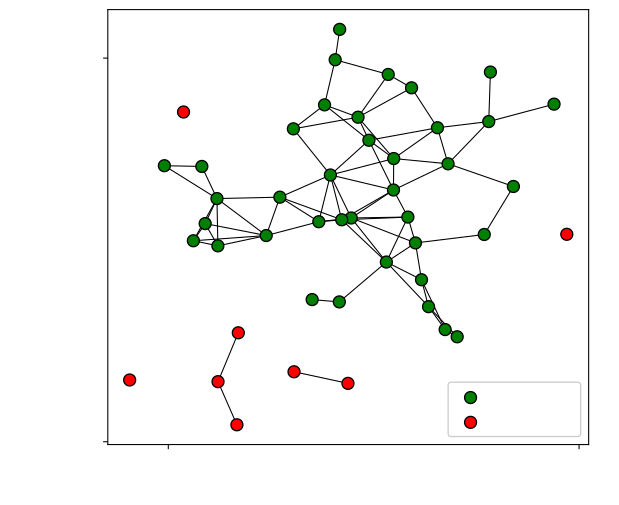}
        \caption{$\psi_3 = \diamonddiamond_{[0,1000]} \sr_{1000,2000}(\varphi_1)$}
        \label{fig:bike-psi3}
    \end{subfigure}

    \caption{Melbourne bike sharing network~(a) and corresponding example SpaRV evaluations (b)-(d).}
\end{figure*}

\subsection{Bike Sharing System}

In an urban bike-sharing system, bikes are distributed over a spatial network of docking stations. A station may run out of bikes when demand exceeds supply.
E-bikes have a maximum range of approximately 35 miles before needing to be recharged~\cite{aventon2022ebike_range}.
To reflect this constraint in our case study, we require that if a user rents a bike at station $A$, they are asked to return it to
a direct neighbor $B$ of $A$, after which they can pick up another bike to continue their journey. 
If a station is out of bikes, there should exist a nearby station with availability (\emph{recoverability}), and post-recovery, the presence of stations with bike availability should be maintained over a reasonable travel distance (\emph{persistency}), since the user has to switch bikes at successive stations along the route.


Let $\varphi_1=B>0$, where $B$ is the number of bikes at a station. 
$\psi_1$ is an atomic SpaRS formula, while $\psi_2$ and $\psi_3$ reflect the extension of $\psi_1$ with spatial operators.
$\psi_1$ requires within distance $d_1$, there exists a station that has bikes; and from that station, there exists a route of length at least $d_2$ along which all stations have bikes.   
\[
\psi_1 = \sr_{d_1,d_2} (\varphi_1) 
\]

The SpaRS formula $\psi_2$ specifies the following requirement: within distance $d_3$, one can reach a \emph{well-served station}: a station $s$ such that every station within distance $d_5$ of it, including $s$ itself, satisfies $\varphi_1$, and
from there, the user can consecutively visit well-served stations along a route of length at least $d_4$.
\begin{equation*}
    \psi_2 = \sr_{d_3, d_4} (\boxbox_{[0,d_5]} \varphi_1 )
\end{equation*}

The SpaRS formula $\psi_3$ specifies the requirement: within distance $d_6$, there is a station satisfying 
$\psi_1$.
\begin{equation*}
    \psi_3 = \diamonddiamond_{[0,d_6]} \sr_{d_1,d_2}(\varphi_1 )
\end{equation*}

$d_1,d_2,\ldots,d_6$ are in units of meters. We obtained bike docking station location data (longitudes and latitudes) and bike quantities (all of which happened to be greater than zero) for the city of Melbourne~\cite{melbourne_bike_docks}, and rendered them in Figure~\ref{fig:bike-map}. For our experiments, we randomly set half of the docking stations to have no bikes, i.e., $B=0$.  Two stations are connected if they are a distance of at most 800 meters apart. 





\begin{table}[h]
\setlength{\tabcolsep}{6pt}
\centering
\begin{tabular}{c c c c}
\toprule
Location & SpaRV of $\psi_1$ & SpaRV of $\psi_2$ & SpaRV of $\psi_3$ \\
\midrule
1  & $\{(1000, -604)\}$ 
   & $\{(1000, 396)\}$ 
   & $\{(1000, -604)\}$ \\ \addlinespace[4pt]

24 & $\{(256, 5409)\}$ 
   & $\{(256, 2951)\}$ 
   & $\{(1000, 5409)\}$ \\ \addlinespace[4pt]

\multirow{2}{*}{31}
   & $\{(124, -2000),$ 
   & $\{(-1791, 2068),$ 
   & $\{(325, 6442)\}$ \\
   & $(-167, 6442)\}$ 
   & $(-3479, 2951)\}$ 
   & \\ \addlinespace[4pt]

\multirow{2}{*}{41}
   & $\{(544, 4802),$ 
   & $\{(-340, 2068),$ 
   & $\{(1000, 5356),$ \\
   & $(80, 5356)\}$ 
   & $(-1045, 2951)\}$ 
   & $(223, 5542)\}$ \\
\bottomrule
\end{tabular}
\caption{SpaRV of $\psi_1$, $\psi_2$, and $\psi_3$ at different locations}
\label{tab:bike_sparv}
\end{table}

We evaluated the SpaRV of $\psi_1, \psi_2$ and $\psi_3$ on the graph in Figure~\ref{fig:bike-map}. If the SpaRV at a location contains a pair $(x_r, x_p)\succre \mathbf{0}$, then the corresponding SpaRS formula is satisfied at this location.
Figure~\ref{fig:bike-psi1} shows the truth value of $\psi_1$, where $d_1=1000, d_2=2000$.   
We find that most of the locations satisfy $\psi_1$. We list the SpaRV of $\psi_1$ at selected locations in Table~\ref{tab:bike_sparv}. For example, for location~24, the best route is $24\rightarrow 11\rightarrow 45\rightarrow 36\rightarrow 18\rightarrow 7\rightarrow 40\rightarrow 20\rightarrow 18\rightarrow 33\rightarrow 36\rightarrow 29\rightarrow 14\rightarrow 21$. Location~11 is the first to satisfy $\varphi_1$ along this route. Thus, recoverability is associated with the prefix $24\rightarrow 11$, whose length is $rec=744$, whereas persistency is associated with the suffix $11\rightarrow 45\rightarrow \cdots \rightarrow 21$, whose length is $per=7409$. Thus, we have $(x_r, x_p)= (1000-rec, per-2000) = (256, 5409)$. The SpaRV of $\psi_1$ at locations 31 and 41 has two pairs since there are two optimal routes, one with better recoverability and the other with better persistency. Similarly, Figures~\ref{fig:bike-psi2} and~\ref{fig:bike-psi3} show the truth values of $\psi_2$ and $\psi_3$, and their SpaRV at selected locations is also shown in Table~\ref{tab:bike_sparv}. 


\begin{table}[t]
\centering
\setlength{\tabcolsep}{3pt}
\renewcommand{\arraystretch}{1.1}
\resizebox{\columnwidth}{!}{%
\begin{tabular}{lcccccc}
\toprule
 &
\makecell{Max Edge\\Length (m)} &
\makecell{$B>0$\\Ratio} &

\makecell{Edge\\Count} &
\makecell{Max Sat.-Comp.\\Edge Count} &
\makecell{SpaRS\\Time (s)} &
\makecell{SREL\\Time (s)} \\
\midrule
$\psi_1$ & 800  & 0.5 & 81  & 13 & 0.002 & 0.042 \\
$\psi_1$ & 800  & 0.3 & 81  & 8  & 0.001 & 0.036 \\
$\psi_1$ & 800  & 0.7 & 81  & 37 & 3.953 & 0.026 \\
$\psi_1$ & 900  & 0.5 & 105 & 17 & 0.004 & 0.067 \\
$\psi_1$ & 1000 & 0.5 & 131 & 26 & 0.050 & 0.135 \\
$\psi_2$ & 800  & 0.5 & 81  & 13 & 0.002 & 0.005 \\
$\psi_3$ & 800  & 0.5 & 81  & 13 & 0.008 & 0.029 \\
\bottomrule
\end{tabular}%
}
\caption{Execution time under different graph settings}
\label{tab:exec_time_compare}
\end{table}

Table~\ref{tab:exec_time_compare} reports the execution time under different experimental settings. The column \emph{Maximum Edge Length (m)} is the distance threshold under which two stations are connected; increasing it yields a greater \emph{Edge Count}. \emph{$B>0$ Ratio}\, is the fraction of stations with $B>0$ among the $46$ total stations. \emph{Max Sat.-Comp. Edge Count} is the number of edges in the largest connected component induced by stations satisfying $B>0$, which is the part of the graph explored in the persistency computation. The last two columns compare the running time of our SpaRS evaluator and the SREL Boolean monitor. We use MoonLight~\cite{Moonlight}, an implementation of an SREL monitor, to evaluate the corresponding SREL formulas obtained by replacing each S-atom with its equivalent SREL expression. 
We find the SpaRS running time is small when the \emph{Max Sat.-Comp. Edge Count} is small, but can increase significantly when that component becomes large (e.g., for $\psi_1$ with \emph{$B>0$ Ratio} $0.7$). This is consistent with Algorithm~1, whose stage 2 requires exhaustive search over the satisfied component when no Eulerian shortcut applies. By contrast, the SREL monitor is less sensitive to this factor since it checks satisfaction rather than computing recoverability-persistency pairs.

\subsection{Lane Keeping}

\begin{figure*}[t]
    \centering
    \begin{minipage}[t]{0.45\linewidth}
        \centering
        \includegraphics[width=\linewidth]{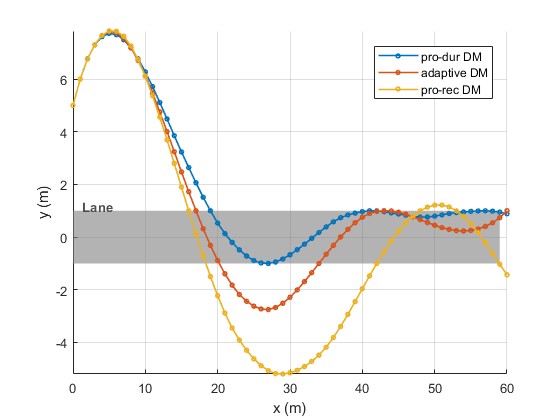}
        \caption{Execution traces for straight lane.}
        \label{fig:straight-lane}
        
    \end{minipage}%
    \hfill
    \begin{minipage}[t]{0.45\linewidth}
        \centering
        \includegraphics[width=\linewidth]{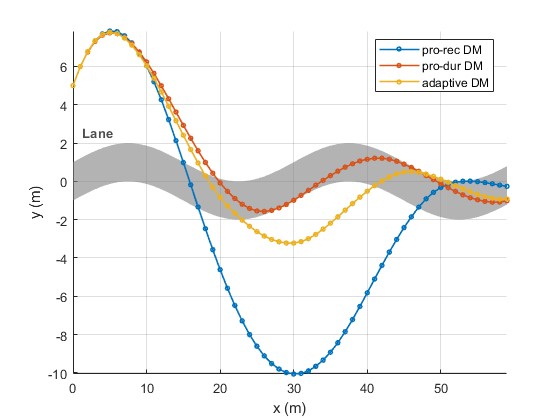}
        \caption{Execution traces for curvy lane.}
        \label{fig:curvy-lane}
    \end{minipage}

\end{figure*}
We adopt the lane-keeping case study from~\cite{Chen2023ResilienC}, which proposes a Model Predictive Control framework to optimize temporal resilience~\cite{chen2022resilience} by solving a MILP problem.
The authors of~\cite{Chen2023ResilienC} simulate lane keeping using a linear time-invariant single-track vehicle model under constant longitudinal speed.
Since the longitudinal speed and time step are constant, the x-coordinates are proportional to the time. This allows us to evaluate their traces for spatial resiliency. 
They tested their control framework on the  curvy track in Figure~\ref{fig:curvy-lane}. 
We obtained a number of traces of the vehicle by running their algorithm on the same curvy lane and a newly added straight lane shown in Figure~\ref{fig:straight-lane}. 

The state-space representation of the vehicle model is
\begin{align*}
    \dot{\bm{x}}_{t}= \begin{bmatrix}
0 & 1 & 0 & 0\\
0 & a_{c1} & 0 & a_{c2}\\
0 & 0 & 0 & 1\\
0 & a_{c3} & 0 & a_{c4}
\end{bmatrix} \bm{x}_{t} + \begin{bmatrix}
0\\
\frac{2 C_{\alpha F}}{m}\\
0\\
\frac{2l_F C_{\alpha F}}{I_z}
\end{bmatrix} u_t,\hspace{0.6em} x_0 = [5, 6, 0, 2]^T
\end{align*}
where the state vector $\bm{x}_t=[y,\dot{y},\omega,\dot{\omega}]^T$,
with $y$ being the lateral position, $\dot{y}$ the lateral velocity, $\omega$ the yaw angle, and $\dot{\omega}$ the yaw velocity. Control actions $u_t$ are steering angles of the vehicle, which are bounded by the vehicle's physical limitations: 
\begin{align*}
|u_t|\leq 0.72\;\text{rad},\hspace{2em} |u_t-u_{t+1}|\leq 0.72\;\text{rad}
\end{align*}
The parameters of the vehicle's state-space representation are defined as follows.
\begin{align*}
    a_{c1}&=-\frac{2C_{\alpha F}+2C_{\alpha R}}{m v}
    &a_{c2}&= -\frac{2l_{F}C_{\alpha F}-2l_{R}C_{\alpha R}}{mv}-v\\
    a_{c3}&=-\frac{2l_{F}C_{\alpha F}-2l_{R}C_{\alpha R}}{I_{z}v}
    &a_{c4}&= -\frac{2l^2_{F}C_{\alpha F}+2l^2_{R}C_{\alpha R}}{I_{z}v}
\end{align*}
where $I_{z}$ is the inertial moment around the vehicle's $z$ axis; $l_{F}$ and $l_{R}$ are the distances between the center of gravity and the front and rear axles, respectively. Constants $C_{\alpha F}$ and $C_{\alpha R}$ are the front and rear cornering stiffness, respectively; $v$ is the constant nominal longitudinal speed. Letting $\Delta t=0.1$ secs be the length of one time-step, we have $\bm{x}_{t+1}=\bm{x}_{t}+\dot{\bm{x}}_{t}\cdot\Delta t$.

The lane-keeping objective in~\cite{Chen2023ResilienC} is formulated as an STL safety requirement that the lateral position remains within lane borders over time. 
We generate trajectories for the decision-makers (DMs) used in~\cite{Chen2023ResilienC}. A DM selects a single solution from a set of optimal solutions according to a certain preference, specifically, \emph{pro-recoverability}, \emph{pro-durability}, and \emph{adaptive} strategies. The authors of~\cite{Chen2023ResilienC} consider temporal resilience, which is based on recoverability and durability, and use Model Predictive Control to obtain the action sequence resulting in optimal temporal resilience.

The \emph{pro-recoverability} and \emph{pro-durability} DMs will select the action corresponding to  maximum recoverability and maximum durability, respectively. 
The \emph{adaptive} DM switches to pro-recoverability when maximum recoverability is smaller than maximum durability, and to pro-durability otherwise.
It represents a preference for the objective harder to achieve.

Each run produces a discrete trajectory of $(x,y)$ coordinates $\xi^{(k)} = \{(x_t, y_t)\}_{t=0}^{T}$, which we treat as an observational signal for spatial resiliency evaluation.  Figure~\ref{fig:straight-lane} shows the traces of the car on a straight lane, while Figure~\ref{fig:curvy-lane} displays the generated traces on a curvy lane, which are identical to those in~\cite{Chen2023ResilienC}.

\begin{table}[t]
\setlength{\tabcolsep}{10pt}
    \centering

    \begin{tabular}{ccc}
        \toprule
        x-coordinate & Trace & SpaRV \\ 
        \midrule
        0  & pro-recoverability & $\{(0.84, -27.37)\}$ \\ \addlinespace[4pt]
        19 & pro-recoverability & $\{(-4.66, -23.66)\}$ \\ \addlinespace[4pt]
        49 & pro-recoverability & $\{(15.98, -24.74)\}$ \\ \addlinespace[4pt]
        0  & pro-durability     & $\{(-1.56, 10.50)\}$ \\ \addlinespace[4pt]
        0  & adaptive           & $\{(0.09, -26.45)\}$ \\ \addlinespace[4pt]
        21 & adaptive           & $\{(6.55, -4.66)\}$ \\ 
        \bottomrule
    \end{tabular}
    \caption{SpaRV of $\psi$ along  Fig.~\ref{fig:straight-lane} traces} 
    \label{tab:straight-lane}
\end{table}

\begin{table}[t]
\setlength{\tabcolsep}{10pt}
    \centering
    \begin{tabular}{ccc}
        \toprule
        x-coordinate & Trace & SpaRV \\ 
        \midrule
        0  & pro-recoverability & $\{(1.55, -26.94)\}$ \\ \addlinespace[4pt]
        18 & pro-recoverability & $\{(-13.99, -17.79)\}$ \\ \addlinespace[4pt]
        0  & pro-durability     & $\{(-3.00, 9.73)\}$ \\ \addlinespace[4pt]
        0  & adaptive           & $\{(-1.11, -25.54)\}$ \\ \addlinespace[4pt]
        23 & adaptive           & $\{(1.42, -11.83)\}$ \\ 
        \bottomrule
    \end{tabular}
    \caption{SpaRV of $\psi$  along Fig.~\ref{fig:curvy-lane} traces}
    \label{tab:curvy-lane}
\end{table}

Let $\psi=S_{20, 30}(Lane\_lower \leq y\leq Lane\_upper)$. For the straight lane, $\psi=S_{20, 30}(-1 \leq y\leq 1)$. For the curvy lane, $\psi=S_{20, 30}(\sin(\pi x/15)-1 \leq y\leq \sin(\pi x/15)+1)$. We run the evaluation algorithm on each trace. The obtained SpaRV of $\psi$ at selected locations along each trace of the straight lane and the curvy lane are shown in Tables~\ref{tab:straight-lane} and~\ref{tab:curvy-lane}, respectively.
In Table~\ref{tab:straight-lane},
the SpaRV of $\psi$ for the traces generated by the pro-durability, adaptive, and pro-recoverability DMs at location x=0 are $\{(0.84,-27.37)\}, \{(-1.56,10.50)\}, \{(0.09, -26.45)\}$, respectively.
In Table~\ref{tab:curvy-lane}, the SpaRV of $\psi$ for the pro-durability, adaptive, and pro-recoverability DMs in the curvy lane at location x=0 are $\{(1.55,-26.94)\}, \{(-3.00, 9.73)\}, \{(1.42, -11.83)\}$, respectively.
By observing the semantics at location x=0 of each trace, we find the pro-recoverability DM tends to generate a trace satisfying spatial recoverability, and the pro-durability DM tends to generate a trace satisfying spatial persistency, while the adaptive DM has more uncertainty (satisfying spatial recoverability on the straight lane but violating both spatial recoverability and persistency on the curvy lane). 

Table~\ref{tab:straight-lane} gives the SpaRV of $\psi$ for three representative straight-lane locations in the pro-recoverability DM trace corresponding to each time it leaves the lane, i.e., locations x= 0, 19, and 49 of the pro-recoverability trace. Table~\ref{tab:curvy-lane} is similar, but this time for the curvy lane.

\vspace{-0.1in}
\subsection{Solar Power-driven Rover}

In the solar power-driven rover case study, we assume the rover’s available solar power varies across locations due to slope, shadows, and dust, and the rover adapts its behavior based on the local power it can harvest. We use $P$ to denote the amount of available solar power. We consider two operational modes: a conservative \emph{cruise} mode when the rover is at a location with moderate solar power ($10 \le P < 20$), and a high-performance \emph{science} mode when the rover is in high-power locations ($P \ge 20$), where the rover can run energy-hungry instruments and travel faster. In locations where $P<10$, the rover can rely on its onboard battery to travel in order to return to moderate or high power locations.

\begin{figure}[t]
  \centering
  \includegraphics[width=0.85\linewidth]{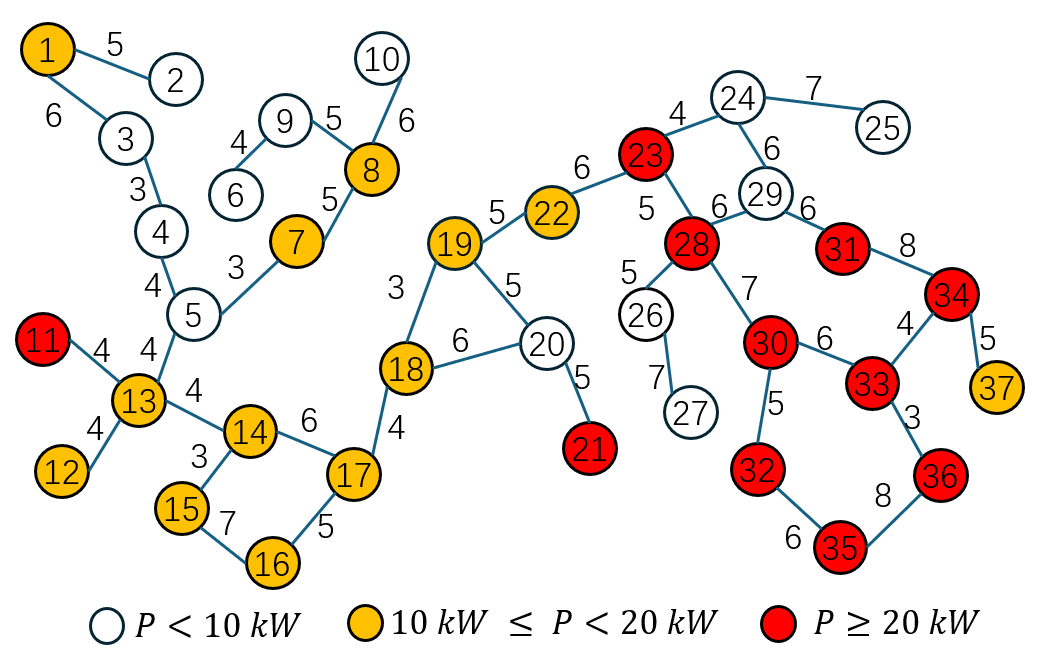}
  \caption{Solar power map.  Node colors capture available solar power.}
  \label{fig:solar_rover_power_graph}
  \vspace{-0.1in}
\end{figure}

Figure~\ref{fig:solar_rover_power_graph} illustrates one such map, where white nodes indicate \emph{low-power} locations ($P<10$), yellow nodes indicate \emph{moderate-power} locations ($10\le P<20$), and red nodes indicate \emph{high-power} locations ($P\ge 20$).
The requirement
$\psi=S_{5,10}\!\left(10 \le P < 20\right)\; \reach_{[0,30]}\;S_{10,20}\!\left(P \ge 20\right)$
captures a ``resilient transition from cruise mode to science mode'' specification: as the rover travels toward a high-power location (within a limited travel budget of $30$ distance units), it should remain in moderate power locations that satisfy $S_{5,10}(10\le P<20)$; i.e., along the way, it always has enough of an energy margin to keep moving and avoid getting stranded by small disturbances (e.g., a short shadowed patch or a slight detour). 
Once it arrives in a high-power location that satisfies $S_{10,20} (P \ge 20)$, the rover should be able to find and stay within $P\ge20$ areas with a larger recoverability and persistency buffer (captured by the stronger $S_{10,20}$ parameters). So it can confidently switch into science mode and keep instruments running for an extended distance without constantly falling back into lower-power behavior. In short, the formula encodes a mission plan where the rover can resiliently transition from stable cruising through moderate-power locations to a reliably maintainable high-power work area within a bounded travel distance.

\begin{figure}[t]
    \centering    \includegraphics[width=0.85\linewidth]{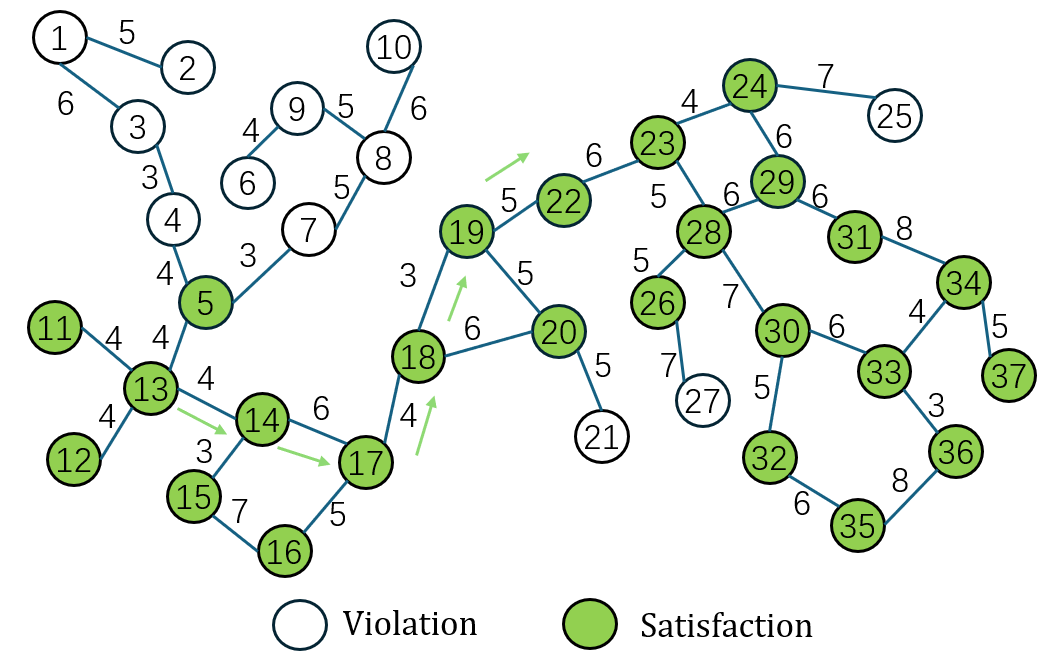}
    \caption{SpaRV evaluation results of $\psi$.}
    \label{fig:solar-power_result}
\end{figure}

\begin{table}[t]
\setlength{\tabcolsep}{5pt}
    \centering
    \begin{tabular}{cc}
        \toprule
        Location & SpaRV \\ 
        \midrule
        5  & \{(1, 21), (5, 17)\} \\ \addlinespace[4pt]
        13 & \{(4, 26), (5, 17)\} \\ \addlinespace[4pt]
        23 & \{(10, 26)\} \\ \addlinespace[4pt]
        37 & \{(5, 18)\} \\ 
        \bottomrule
    \end{tabular}
    \caption{SpaRV of $\psi$ at different locations}
    \label{tab:solar-power-rover}
\end{table}

We evaluate $\psi$ on the graph in Figure~\ref{fig:solar_rover_power_graph} and obtain the SpaRV. If the SpaRV at a location contains $(x_r, x_p)\succre\mathbf{0}$, then $\psi$ is satisfied at this location. In Figure~\ref{fig:solar-power_result} and Table~\ref{tab:solar-power-rover}, we display the evaluation results of $\psi$.  For example, location~13 satisfies $\psi$ since there exists a route $13\rightarrow14\rightarrow17\rightarrow18\rightarrow19\rightarrow22$ where all the nodes before location~22 satisfy $S_{5,10}(10\le P<20)$, and location~22 satisfies $S_{10,20}(P\ge 20)$. The SpaRV of $\psi$ selects the minimal pairs over the SpaRV of $S_{5,10}\!\left(10 \le P < 20\right)$ at all locations on this route except the last one and the SpaRV of $S_{10,20}\!\left(P \ge 20\right)$ at location 22. The resulting minimal pairs are $(4,26)$ obtained at location $22$ and $(5,17)$ obtained at location $18$.

%% file: 05_Relatedwork.tex
\section{Related work}

The concept of spatial resilience permeates many research areas, including ecology~\cite{Allen2016Ecology, Cumming2011Ecology, Chambers2019Ecology}, chemistry~\cite{https://doi.org/10.1111/ele.12897, Zine2021chemistry}, and socio‐economic systems~\cite{doi:10.1177/0309132513518834, Christmann2012}. 
While these studies are domain-specific, this paper puts forth a formal methods-based approach to model and reason about spatial resilience in CPS. 
Below, we review related work in two key areas: spatial logic for CPS and the formal modeling of resilience.



Spatio-temporal logics have been developed to specify and analyze spatial behavior in CPS.  Signal Spatio-Temporal Logic (SSTL)~\cite{SSTL}, introduced basic spatial operators (e.g., somewhere, surround) on top of STL~\cite{Donz2010STL, Fainekos2009Robustness,Maler2004STL}. 
SpaTeL~\cite{SpaTel} unifies STL with a tree-based spatial logic (TSSL) to describe high-level spatial patterns that evolve over time. In ~\cite{SpaTel}, SpaTeL is used to compute the probability that a networked system satisfies a spatio-temporal property. Orthogonally, SaSTL~\cite{SaSTL} extends STL with spatial aggregation and counting operators, allowing specifications over distributed agents and regions. 
More recently, Spatio-Temporal Reach and Escape Logic (STREL)~\cite{2022STREL} introduces spatial operators into STL in the form of Reach and Escape (see Section~\ref{SEC:SREL}).
Balakrishnan et al.~\cite{Balakrishnan2025AFA} proposes an alternating finite automata construction for STREL specifications, enabling efficient offline and online monitoring of distributed CPS.
Schön and Lindemann~\cite{STrobustness} formulate spatiotemporal robustness of an STL formula as a multi-objective reasoning problem, the solution to which yields a Pareto-optimal set of admissible spatial and temporal perturbations. 
Unlike prior research,
we introduce the concept of spatial resilience in terms of recoverability and persistency.

Researchers have formalized resilience in the temporal domain~\cite{Saoud2023Temporal,chen2022resilience,Hassan2024Resilience, Clark2019resilience}.
Saoud et al.~\cite{Saoud2025TemporalResilience} define the resilience metric as the maximum disturbance under which the system satisfies the requirements expressed in linear temporal logic specifications over finite traces ($\text{LTL}_F$).
The STL-based Resilience Specification (SRS) framework proposed by Chen et al.~\cite{chen2022resilience} considers recoverability and durability for temporal signals. 
Hassan et al.~\cite{Hassan2024Resilience} develop Finite-Time Robust Control Barrier Functions (FR-CBFs) that impose explicit guarantees on both recovery time and post-recovery safety invariance for power inverter networks under worst-case disturbances and cyber-attacks.
Clark et al.~\cite{Clark2019resilience} present a resilience metric to quantify the ability of a system to recover from an attack provided the attack is discovered within a fixed time interval and a fixed recovery budget. Chen et al.~\cite{chen2025cumulative} introduced Cumulative-Time Signal Temporal Logic (CT-STL). It
measures accumulation over time instead of continuity over distance.

In contrast, our proposed SpaRS resiliency framework supports reasoning about recoverability and persistency in a spatial logic framework. 
Other research has investigated resilient behavior, both spatial and temporal, for planning and control of cyber-physical systems~\cite{Chen2023ResilienC, Ivanov2016attackresilient, Wu2024resilience, chen2016resilientmicrogrids, chen2020automatica}, including autonomous vehicles, microgrids, and multi-agent systems. The focus of this paper is on the formal specification and reasoning of spatial resilience, while spatial resilient control is a direction for our future work.


\vspace{-0.1in}
\section{Conclusion}
\label{sec:conclusion}

In this paper, we presented a logical framework SpaRS for reasoning about spatial resiliency in CPS.  We defined the resiliency atoms of an SREL formula $\varphi$ as the ability of the system to recover from violations of $\varphi$ in a spatially efficient and durable manner. 
SpaRS allows one to combine such resiliency atoms using spatial and Boolean operators. We also introduced SpaRV, a multi-dimensional semantics for SpaRS. which is interpreted as a non-dominated set of $(x_r, x_p)$ pairs, which respectively quantify (in spatial units)
how quickly the underlying system recovers from a property violation and for how long it satisfies the property thereafter. We proved that our SpaRV semantics is sound and complete w.r.t.\ SREL's Boolean semantics, and
illustrated our new resiliency framework with three case studies.
In summary, the contributions of our work lie not just in establishing theoretical foundations of spatial resiliency, but also in providing a method to equip spatial logic with multi-dimensional semantics.
Such an approach could be extended to support arbitrary multi-requirement specifications beyond resiliency.

%% file: 06_Biographies.tex
\begin{IEEEbiography}
[{\includegraphics[
    width=1in,
    height=1.25in,
    clip,
    keepaspectratio
]{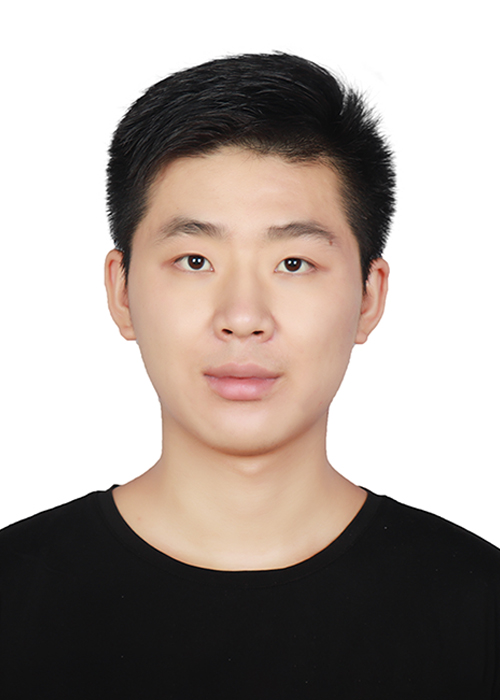}}]
{Zeyu Zhang}
received the B.S. degree from the School of Information Science and Engineering, Shandong University, Qingdao, China, in 2022.
He is currently pursuing the Ph.D. degree in electrical and computer engineering at Stony Brook University, Stony Brook, NY, USA.

His research interests include cyber-physical systems, spatio-temporal logic, resilient system design and human-computer interaction.
\end{IEEEbiography}

\begin{IEEEbiography}
[{\includegraphics[
    width=1in,
    height=1.25in,
    clip,
    keepaspectratio
]{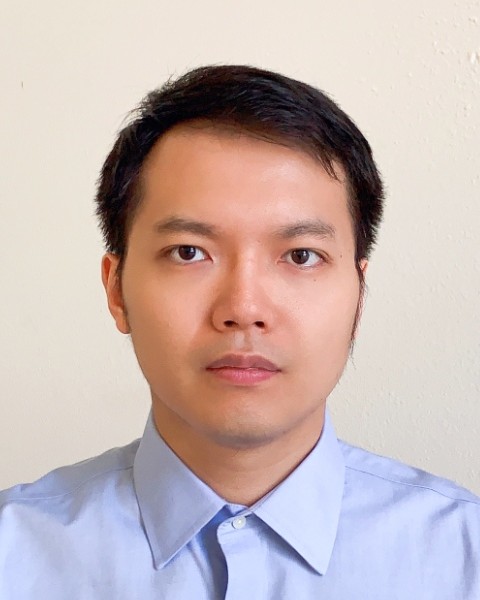}}]
{Hongkai Chen}(Member, IEEE)
is a Research Assistant Professor in the Department of Information Engineering at the Chinese University of Hong Kong. He earned his Ph.D. in Electrical Engineering from Stony Brook University, USA. 

He has published in venues including MobiCom, MobiSys, SenSys, EMSOFT, HSCC, IMWUT, TMC, and npj Digital Medicine. He received several prestigious awards, including ACM SIGBED China 2023 Rising Star Award, 4 Best Paper Awards/nominations, and 3 Best Demo Awards/Runner-ups. He is a member of ACM and ACM SIGBED.
\end{IEEEbiography}

\begin{IEEEbiography}
[{\includegraphics[
    width=1in,
    height=1.25in,
    clip,
    keepaspectratio
]{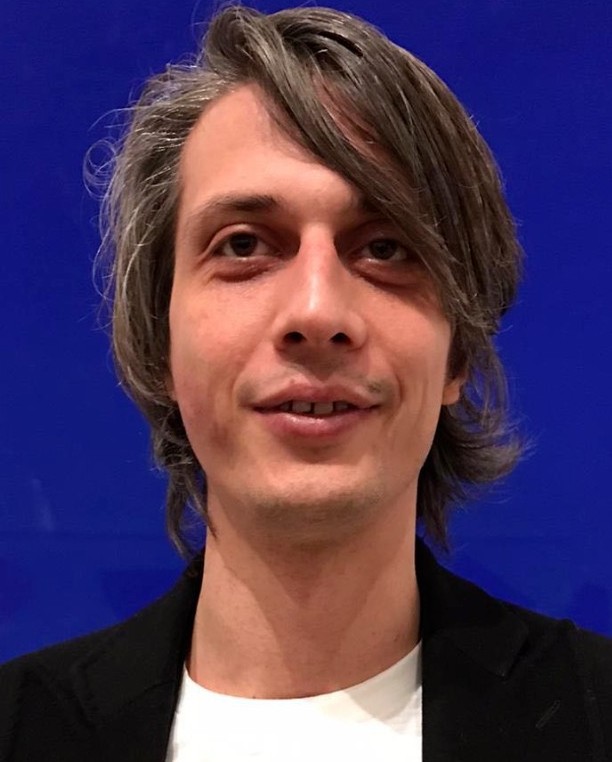}}]
{Nicola Paoletti}
received the Ph.D. degree in information sciences and complex
systems from the University of Camerino, Italy, in 2014. He is
currently a Senior Lecturer in Computer Science with the Department
of Informatics, King's College London, U.K. Previously, he was a
Lecturer with Royal Holloway, University of London, and a
Postdoctoral Researcher with Stony Brook University and the
University of Oxford.

His research interests include cyber-physical systems, formal
verification and synthesis, AI safety and security, and healthcare
and medical applications.
\end{IEEEbiography}

\begin{IEEEbiography}
[{\includegraphics[
    width=1in,
    height=1.25in,
    clip,
    keepaspectratio
]{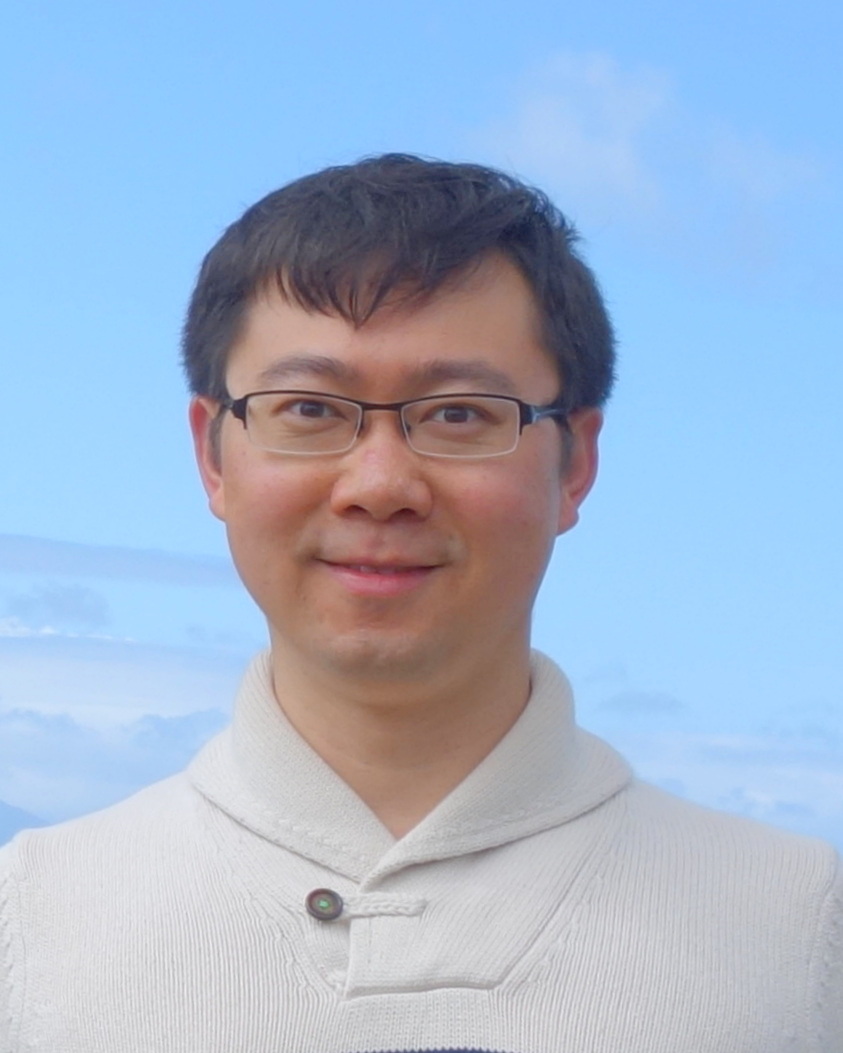}}]
{Shan Lin}
(Senior Member, IEEE) is an associate professor in the Electrical and Computer Engineering Department of Stony Brook University. His current research interests include resilient systems, edge AI systems, and cyber-physical systems. He was a recipient of two best paper awards and the NSF CAREER Award. He received his PhD degree in computer science from the University of Virginia. 

\end{IEEEbiography}

\begin{IEEEbiography}
[{\includegraphics[
    width=1in,
    height=1.25in,
    clip,
    keepaspectratio
]{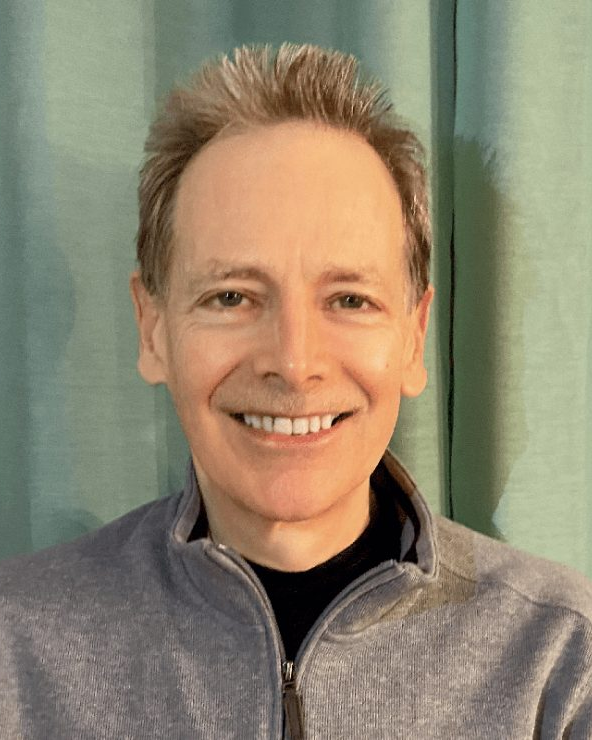}}]
{Scott A. Smolka}
is a SUNY Distinguished Professor at Stony Brook University, Department of Computer Science.  He is an ACM Fellow (since 2022) and
co-recipient, with Paris Kanellakis, of the 2021 Dijkstra award in Distributed Computing.
\end{IEEEbiography}